\documentclass[letterpaper,11pt]{article}
\pdfoutput=1
\usepackage{jheppub}
\makeatletter
\divide\@tempdima\baselineskip
\@tempcnta=\@tempdima
\makeatother
\usepackage[T1]{fontenc}
\usepackage{braket}
\usepackage[dvipsnames]{xcolor}
\usepackage{amsmath,amssymb,amsthm,bm}
\usepackage{graphicx}
\usepackage{booktabs}
\usepackage{array}
\usepackage{hhline}
\usepackage{tikz}
\usepackage{orcidlink}
\usepackage{adjustbox}
\usepackage{pdflscape}
\usepackage{dsfont}
\providecommand{\openone}{\mathds{1}}
\usetikzlibrary{positioning,fit,backgrounds,arrows.meta,calc,decorations.pathmorphing,decorations.pathreplacing,shadows.blur}
\definecolor{fBlue}{HTML}{2171B5}
\definecolor{fRed}{HTML}{CB181D}
\definecolor{fDark}{HTML}{08306B}
\definecolor{fLight}{HTML}{C6DBEF}
\definecolor{forestgreen}{rgb}{0.13, 0.55, 0.13}
\newcommand{\cR}{{\textcolor{red}{r}}}
\newcommand{\cG}{{\textcolor{forestgreen}{g}}}

\providecommand{\Tr}{\operatorname{Tr}}
\providecommand{\ket}[1]{|#1\rangle}
\providecommand{\bra}[1]{\langle#1|}

\providecommand{\braket}[2]{\langle#1|#2\rangle}
\newcommand{\gtwo}{g^{2}}
\newcommand{\Motz}{\mathrm{M}}
\newcommand{\Dloc}{D}
\newcommand{\Nop}{\mathbf{N}}
\newcommand{\Gammaop}{\hat{\Gamma}}
\newcommand{\Ntot}{\mathbf{N}_{\rm tot}}
\newcommand{\MNL}{\widetilde{\mathcal{M}}_2^{\rm NL}}
\newcommand{\MNLex}{\mathcal{M}_2^{\rm NL}}
\newcommand{\Mtwo}{\mathcal{M}_2}
\newcommand{\plaq}{\square}

\newcommand{\Edens}{\mathcal{E}}
\newcommand{\Bdens}{\mathcal{B}}
\newcommand{\Nlink}{N_{\ell}}
\newcommand{\Nplaq}{N_{\square}}
\newcommand{\half}{\tfrac12}
\newcommand{\placeholder}[2]{\fbox{\parbox[c][#1][c]{0.94\linewidth}{\centering
  \small\color{red}#2}}}

\title{\Large\scshape \texorpdfstring{\boldmath$(3{+}1)$D}{(3+1)D} SU(2) Yang--Mills lattice gauge theory with tree tensor networks 
{\Large -- gauge observables, entanglement, and magic}
}

\author[a]{Raghav~G.~Jha\,\orcidlink{0000-0003-2933-0102},}
\author[a]{Jaber~I.~Taher\,\orcidlink{0009-0003-0189-4317},}
\author[b]{Bojko~N.~Bakalov\,\orcidlink{0000-0003-4630-6120},}
\author[a]{Alexander~F.~Kemper\,\orcidlink{0000-0002-5426-5181}}

\affiliation[a]{Department of Physics and Astronomy, North Carolina State University, Raleigh, North Carolina 27695, USA}
\affiliation[b]{Department of Mathematics, North Carolina State University, Raleigh, North Carolina 27695, USA}

\emailAdd{raghav.govind.jha@gmail.com}
\emailAdd{mtaher@ncsu.edu}
\emailAdd{bnbakalo@ncsu.edu}
\emailAdd{akemper@ncsu.edu}

\begin{document}

\abstract{We present the first study of the ground state of $(3{+}1)$-dimensional SU(2) Hamiltonian lattice gauge
theory with staggered fermions in the hardcore-gluon truncation, using gauge-invariant dressed sites
and tree tensor networks (TTNs). Solving the non-Abelian Gauss law at every vertex gives a local
Hamiltonian with site dimensions $13$, $30$, $72$, and $178$ at corner, edge, face, and bulk vertices.
On a $4\times4\times4$ lattice, which corresponds to $384$ qubits, we follow the electric, magnetic,
and particle densities, the entanglement and bounds on nonlocal magic
from strong to weak coupling. Exact diagonalization of the $2\times2\times2$ lattice shows that the
entanglement comes from mesons (quark--antiquark pairs joined by flux through the cut) at strong
coupling and from closed flux loops that pierce the cut at weak coupling; the two channels exchange
dominance at $g\approx1.2$, close to the first-order perturbative estimate $g\approx1.25$. On the
$4\times4\times4$ lattice at bond dimension $256$, the mean plaquette rises as $g$
decreases, and the particle density has a broad maximum at intermediate coupling around $g \approx 1.2$. The entanglement entropy and the upper bound on the nonlocal magic are nearly proportional and are
among the observables most sensitive to the bond dimension. Unlike in one and two spatial dimensions, the upper bound on nonlocal magic
shows no clear peak in the crossover region, possibly because it has not converged. Our TTN states
capture most of the meson contribution to the entanglement but little of the loop contribution. Since
the entanglement of a gapped ground state is conjectured to grow with the area of the cut, the bond
dimension needed to reproduce it grows at least exponentially with that area, which makes
three-dimensional non-Abelian gauge theories at weak coupling natural targets for fault-tolerant
quantum computers.}

\maketitle
\flushbottom

\section{Introduction}\label{sec:intro}

Lower-dimensional gauge theories are important toy models~\cite{Zohar:2012ts,Zohar:2014qma,Bazavov:2019qih,Davoudi:2020yln,Zohar:2021nyc, Bauer:2021gek,Mathew:2024bed,Ale:2024uxf, Ale:2025sxz,Naravane:2026zjk,Jha:2026ror,Rouxinol:2026eur,Jha:2026magic2d, Kaji:2026znd}, 
however, they are not practically relevant, since our world is four-dimensional at large scales. The non-Abelian gauge theory with SU(3) symmetry in 3+1 dimensions, known as quantum chromodynamics (QCD) is the accepted theory of strong interaction that explains (as far as we know) the interactions inside the nucleus. However, many of its interesting non-perturbative (low-energy) features that depend on real-time dynamics~\cite{Cataldi:2025cyo,Ale:2024uxf,Jha:2024jan}, finite baryon
density~\cite{ Aarts:2015tyj,Nagata:2021ugx,Alexandru:2020wrj,Bloch:2021mjw}, and topological 
terms~\cite{Vicari:2008jw,Funcke:2019zna} remain out of reach of any classical method in 3+1 dimensions. The reason is that Monte Carlo sampling breaks down in all three cases. Each of them makes the path-integral weight of a field configuration complex, and the resulting sign problem makes importance sampling, on which the success of lattice QCD rests, exponentially costly in the volume~\cite{Troyer:2004ge,Gattringer:2016kco}. The Hamiltonian formulation of Wilson-type~\cite{Wilson:1974sk} lattice gauge theories~\cite{Kogut1975} needs no importance sampling and is the common language of tensor networks
(TNs) and quantum simulation~\cite{Wiese2013,Zohar2016,Dalmonte2016,Banuls2020}. However, the cost is a Hilbert space that grows exponentially with the volume and is constrained by Gauss's law at every vertex. 

Tensor networks constitute an important tool for studying Hamiltonian lattice gauge theories~\cite{Magnifico:2024eiy}. They have led to accurate results for lattice gauge theories in one spatial dimension~\cite{Banuls2013,Jha:2026ror}, and tree tensor networks (TTNs)~\cite{Shi2006,Tagliacozzo2009,Gerster2014,Silvi2019} have carried them to $(2{+}1)$D and
$(3{+}1)$D QED~\cite{Felser2020,Magnifico2021,Zwolfer2026} and to $(2{+}1)$D SU(2) theory in a local gauge-invariant formulation~\cite{Cataldi2024, Jha:2026magic2d}. The non-Abelian gauge theory in three dimensions is harder for three reasons. The first reason is that the gauge-invariant site dimension grows steeply with the coordination number, to $178$ for a bulk vertex in the minimal truncation against $30$ in two dimensions. The second is that the magnetic term is a four-body operator on plaquettes of three orientations. The third reason is that the entanglement of a gapped ground state across a plane is conjectured to obey an area law, so the bond dimension of a tree or matrix-product
network must grow exponentially with the cross-section~\cite{Eisert2010}. However, entanglement alone does not set the cost of classical simulation. Stabilizer states can be highly
entangled and still be simulated efficiently~\cite{Gottesman1998}; classical hardness requires nonstabilizerness, or magic~\cite{Bravyi2005,Veitch2014}. The stabilizer R\'enyi entropy (SRE)~\cite{Leone2022} makes magic
computable in many-body systems~\cite{Haug2023,Lami2023,Tarabunga2023}, and it has been studied in lattice gauge theories~\cite{Tarabunga2023,Froland2026,Santra:2025dsm}, including truncated SU(2) with matter in one~\cite{Jha:2026ror} and two~\cite{Jha:2026magic2d} spatial dimensions. For a gauge theory the total SRE (also referred to as \emph{magic}) depends on how the gauge-invariant site spaces are encoded into qubits~\cite{Jha:2026magic2d}. The \emph{nonlocal} magic~\cite{White2021,Cao2024,Qian2025} is the part
that no unitary acting separately on the two sides of a cut can remove. It is independent of the
encoding, and it is bounded above and below by functions of the Schmidt spectrum of the cut, which a
tensor network provides directly.

In this paper, we take a \emph{small} step towards the goal of studying SU(3) lattice gauge theory in 3+1 dimensions with classical computers. We  simplify the gauge group to SU(2) without reducing the dimensionality of the problem. Of course, even this task is not \emph{easy} for classical computers, and due to this hurdle there has been no study of preparing ground states \emph{with matter} 
using tensor networks or classical many-body wavefunction simulations method for any truncation of SU(2) gauge theory in $3+1$ dimensions. Any numerical approach to Hamiltonian lattice gauge theory that stores the state in a finite basis, as tensor networks and qubit-based quantum computers do, must truncate the degrees of freedom of the gauge field. A gauge link in the Kogut--Susskind Hamiltonian carries the infinite space of functions on the gauge group, spanned by the representations $j=0,\half,1,\cdots$,
and keeping $j\le j_{\max}$ leaves a finite space per link similar to the quantum link models~\cite{Horn:1981kk,Orland:1989st,Chandrasekharan1997,Brower1999}. The smallest truncation that
keeps the non-Abelian color structure, $j_{\max}=\half$, which allows a link to be empty or to carry one
quantum of flux, is referred to as the \emph{hardcore-gluon} truncation~\cite{Cataldi2024,Jha:2026ror,Jha:2026magic2d}. Splitting each link into two halves, or
rishons, and solving Gauss's law exactly at every vertex turns the theory into a model of
gauge-invariant dressed sites, in which only the agreement of the two halves of each
link remains to be imposed. The continuum limit lies at $g\to0$, where the magnetic term drives every plaquette variable toward
$U_\square=\openone$, so that $\langle\frac12\mathrm{Re\,Tr}\,U_\square\rangle\to1$. In the electric
basis, a wave function concentrated at $U_\square=\openone$ needs all representations with nearly
equal weight. With $\chi_j(U)$ the trace of $U$ in the spin-$j$ representation, the partial sums
$\sum_{j\le j_{\max}}(2j+1)\,\chi_j(U_\square)$ form a peak at $U_\square=\openone$ that narrows as $j_{\max}$
grows, and only as $j_{\max}\to\infty$ do they become the delta function $\delta(U_\square,\openone)$ on
SU(2), defined with respect to the Haar measure.\footnote{The same expansion is the weak-coupling limit of the standard character expansion of the Euclidean Boltzmann weight~\cite{Bazavov:2019qih}. For the SU(2) Wilson action,
$e^{(\beta/2)\mathrm{Tr}\,U}=\sum_j(2j+1)\,c_j(\beta)\,\chi_j(U)$ with $c_j=2I_{2j+1}(\beta)/\beta$.
As $\beta\to\infty$ (weak coupling; $\beta=4/g_{\rm E}^2$ for SU(2), with $g_{\rm E}$ the Euclidean coupling), every ratio $c_j/c_0=I_{2j+1}(\beta)/I_1(\beta) \to 1$ and the
normalized weight approaches $\delta(U,\openone)$; as $\beta \to0$, $c_j/c_0\propto\beta^{2j}$ and a
few representations suffice.} A finite $j_{\max}$ therefore cannot form this state. For a single
plaquette, the largest value of $\langle\frac12\mathrm{Re\,Tr}\,U_\square\rangle$ is
$\cos[\pi/(2j_{\max}+2)]$, which reaches $1$ only as $j_{\max}\to\infty$. At $j_{\max}=\half$, it is $\half$ (Sec.~\ref{sec:loops}).

The truncated model therefore has no continuum limit by itself, but at fixed lattice spacing it is a well-defined lattice gauge theory with dynamical quarks, and truncations of this kind have
been proposed for quantum simulation~\cite{Byrnes:2005qx}. We track gauge observables, entanglement, and nonlocal magic for different values of $g$, and we find different behavior in the weak- and strong-coupling regimes. The physical interpretation of our results is as follows. 
At strong coupling the ground state is the staggered vacuum dressed by nearest-neighbor mesons,  a quark and an antiquark on adjacent sites joined by one link of
flux; at weak coupling the plaquette term fills it with closed loops of flux. A meson carries one fermion across the cut and puts flux on one cut link; a loop carries no fermion and puts flux on the two cut links of a plaquette that straddles the cut. Their amplitudes fall as $1/\gtwo$ and $1/g^4$, and a
first-order estimate puts their crossing at $g\approx1.25$ for $m=1$ (Appendix~\ref{app:cmcl}), inside the crossover where the nonlocal magic of lower-dimensional gauge theories peaks~\cite{Jha:2026ror,Jha:2026magic2d}. 
The ground states we prepare with tree tensor networks contain most of the meson contribution to the entanglement but little of the loop contribution, even at $\chi=256$. 

\begin{figure}[tp]
  \centering
  \includegraphics[width=0.82\textwidth]{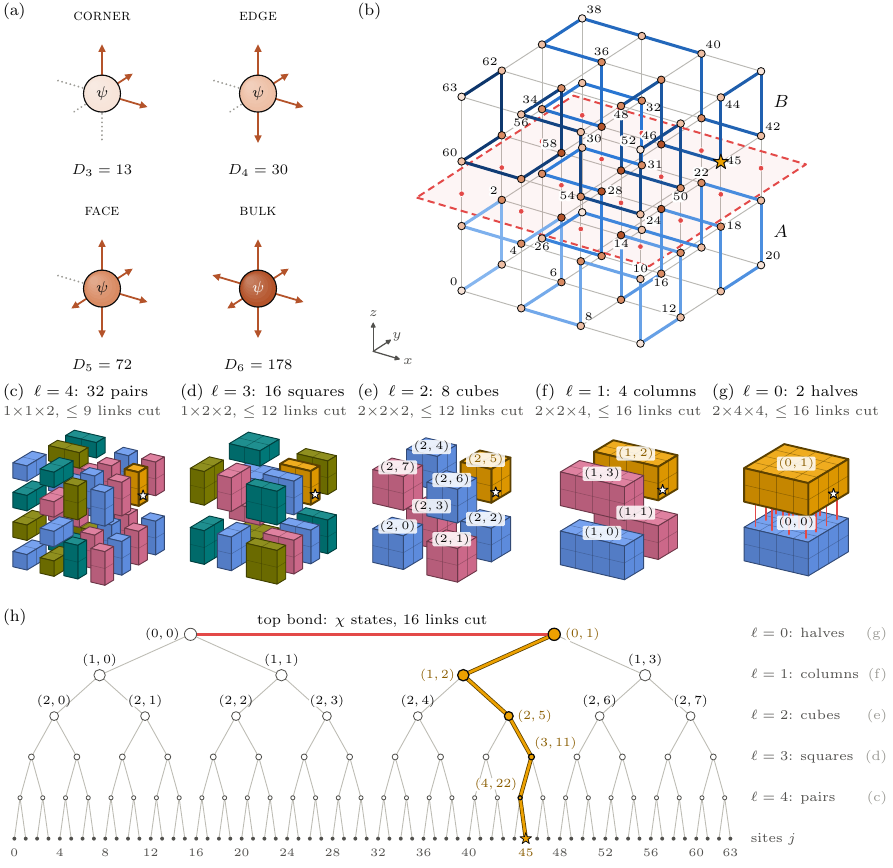}
  \caption{Dressed sites, the central (root) cut, and the tree tensor network (TTN). (a)~The four kinds of dressed site on an open cubic lattice, by the number $k$ of rishon legs (solid arrows; dotted: absent at the boundary). (b)~The open $4^3$ lattice, with $8$ corner, $24$ edge, $24$ face, and $8$ bulk sites, numbered $j=0,\dots,63$ along a three-dimensional \emph{Hilbert curve}, which is also the order of the leaves of the tree; the curve darkens from light blue at $j=0$ to dark blue at $j=63$. The central cut (red dashed) crosses $L^2=16$ links and the curve once, between sites $31$ and $32$. We compute entanglement and nonlocal magic using this bipartition. (c)--(g)~The blocks of sites below the tensors of each layer $\ell$ of the tree with the box that holds site $j=45$ (star) in gold. (h)~The tree, with the path from site $45$ to the root bond in gold.}
  \label{fig:lattice}\label{fig:ttntree}
\end{figure}

The outline of the paper is as follows. In Section~\ref{sec:theory}, we formulate the theory with gauge-invariant dressed sites in the hardcore-gluon truncation, count the site dimensions and their matter-number blocks, and set up $U(1)$-symmetric TTNs in the zero-baryon sector. In Section~\ref{sec:obs}, we 
define the observables: the energy terms, the electric, magnetic, and particle densities, and the entanglement and nonlocal magic across the central cut, with the lower bound $-\log_2(1-4F)$ from the anti-flatness $F$ of the Schmidt spectrum~\cite{Jha:2026magic2d}. In Section~\ref{sec:results}, we present our numerical results and end the paper with Section~\ref{sec:discussion} where we  discuss the implications for classical and quantum simulation. Additional details about the staggered-fermion conventions, the construction of the dressed sites, and the perturbative estimate of the meson-loop crossover are given in Appendices~\ref{app:staggered}, \ref{app:dressed}, and \ref{app:cmcl} respectively.

\section{Model and approach}\label{sec:theory}

\subsection{Lattice Kogut-Susskind Hamiltonian}\label{sec:ks}
We consider SU(2) gauge theory with one flavor of staggered fermions~\cite{Kogut1975} on an open
cubic lattice $\Lambda$ of $V=L_xL_yL_z$ sites with a given site denoted by $\bm x=(x,y,z)$. Each site carries a two-color
fermion $\psi_{\bm x}=(\psi_{\bm x,\cR},\psi_{\bm x,\cG})^{T}$, and each link
starting at $\bm x$ in the $\mu$-direction
carries a gauge link $U_{\bm x,\mu}$ with its color-electric field $E_{\bm x,\mu}$. In lattice units with $a=1$, the
Kogut--Susskind Hamiltonian is: 
\begin{align}
  \mathbf{H}  &= m\sum_{\bm x}s(\bm x)\sum_{c}
     \psi^\dagger_{\bm x,c}\,\psi_{\bm x,c} +\frac{\gtwo}{2}\sum_{\bm x,\mu}\sum_{a=1}^{3}
     \hat E^a_{\bm x,\mu}\,\hat E^a_{\bm x,\mu} - \Big[ it\sum_{\bm x,\mu}\eta_\mu(\bm x)\sum_{c,c'}
     \psi^\dagger_{\bm x,c}\,U^{cc'}_{\bm x,\mu}\,\psi_{\bm x+\hat\mu,c'} + \text{H.c.} \Big] \nonumber \\
     &-\frac{1}{2\gtwo}\sum_{\bm x}\sum_{\mu<\nu}\sum_{c_1,c_2,c_3,c_4}\Big[
     U^{c_1c_2}_{\bm x,\mu}\,U^{c_2c_3}_{\bm x+\hat\mu,\nu} \big(U^{c_4c_3}_{\bm x+\hat\nu,\mu}\big)^\dagger
     \big(U^{c_1c_4}_{\bm x,\nu}\big)^\dagger
   +U^{c_1c_4}_{\bm x,\nu}\,U^{c_4c_3}_{\bm x+\hat\nu,\mu}\big(U^{c_2c_3}_{\bm x+\hat\mu,\nu}\big)^\dagger
     \big(U^{c_1c_2}_{\bm x,\mu}\big)^\dagger\Big].
  \label{eq:HKS}
\end{align}
The color indices denoted $c$ run over $\{\cR,\cG\}$ and $a$ labels the three generators of SU(2). The sublattice staggered sign is $s(\bm x)=(-1)^{x+y+z}$; the hopping
$t$ and mass $m$ are set to $1/2$ and $1$ throughout the paper and $g$ denotes the gauge coupling. The staggered phases are $\eta_x=1$, $\eta_y=(-1)^{x}$, and $\eta_z=(-1)^{x+y}$
(Appendix~\ref{app:staggered}). $U^{cc'}_{\bm x,\mu}$ is the $2\times2$ matrix of parallel
transporters, with its first color index at $\bm x$ and its second at $\bm x+\hat\mu$, and
$\hat E^a_{\bm x,\mu}$ generates color rotations of the end of the link at $\bm x$. The first term in the magnetic part of the Hamiltonian is the trace $\Tr U_\square$ of the four links around the
plaquette, $\bm x\to\bm x+\hat\mu\to\bm x+\hat\mu+\hat\nu\to\bm x+\hat\nu\to\bm x$, and the second term is its Hermitian conjugate. In three dimensions, \emph{one} staggered field describes \emph{two} degenerate tastes of four-component Dirac fermions in the continuum limit~\cite{Susskind1977,Catterall2025}, so the continuum target has $N_f=2$. We will not address this complication here. 

The physical states obey Gauss's law, $\hat G^a_{\bm x}\ket{\psi}=0$ at every site. Each link carries two sets of color generators, one at each of its ends: $\hat T^a_{\bm x,+\mu}\equiv\hat
E^a_{\bm x,\mu}$ rotates the end at $\bm x$ (the first index of $U_{\bm x,\mu}$), and $\hat
T^a_{\bm x+\hat\mu,-\mu}$ rotates the end at $\bm x+\hat\mu$ (the second index). With this notation,
\begin{equation}
  \hat G^a_{\bm x}=\hat S^a_{\bm x}+\sum_{\pm\mu}\hat T^a_{\bm x,\pm\mu},
  \qquad a=1,2,3,
  \label{eq:gauss}
\end{equation}
where $\hat S^a_{\bm x}=\sum_{cc'}\psi^\dagger_{\bm x,c}\tfrac12(\sigma^a)_{cc'}\psi_{\bm x,c'}$ is the matter color charge and the sum runs over the (up to six) link ends at $\bm x$. We refer to large $g$ as \emph{strong coupling}, where the electric term dominates and the ground state approaches the bare staggered vacuum without flux, and small $g$ as \emph{weak coupling}, where the
magnetic term dominates and the effects of the truncation become severe.

\subsection{Hardcore gluons, rishons, and dressed sites}\label{sec:rishon}\label{sec:dressed}

The \emph{hardcore-gluon} truncation keeps $j\in\{0,\half\}$, the minimal truncation with both
color flux and magnetic fluctuations. A link then has $1+2\times2=5$ states, labeled by the colors
at its two ends (first at $\bm x$, second at $\bm x+\hat\mu$): $\ket{00}$, $\ket{\cR\cR}$,
$\ket{\cR\cG}$, $\ket{\cG\cR}$, and $\ket{\cG\cG}$, where $0$ marks an empty end.
We write it in terms of 
rishons~\cite{Chandrasekharan1997,Brower1999,Silvi2014,Rico2014,Zohar2015}: each link is split 
into two half-links, each with a fermionic mode $\hat\zeta_c$ that is either empty or holds one color, and
$U^{cc'}_{\bm x,\mu}\propto\hat\zeta_{\bm x,+\mu,c}\,\hat\zeta^\dagger_{\bm x+\hat\mu,-\mu,c'}$.
Physical link states obey the Abelian \emph{link constraint} $\hat n_{\bm x,+\mu}=\hat n_{\bm
x+\hat\mu,-\mu}$, and on them 
\begin{equation}
  \mathbf{E^2}_{\bm x,\mu} = \hat T^2_{\bm x,+\mu}=\hat T^2_{\bm x+\hat\mu,-\mu}
  =\tfrac34\,\hat n_{\bm x,+\mu}\in\{0,\tfrac34\}.
  \label{eq:E2}
\end{equation}
Since the rishons are fermionic, every gauge-invariant term becomes a product of on-site operators of even fermion parity, and no Jordan--Wigner strings are required to ensure correct algebra between sites~\cite{Ballarin2024}; the Hamiltonian can be written \emph{entirely} in terms of bosonic degrees of freedom. A \emph{dressed site} fuses the matter at $\bm x$ with its $k\le6$ rishons
[Fig.~\ref{fig:lattice}(a)] and keeps only the SU(2) singlets. Gauss's law is then solved exactly
and locally, and only the link constraint remains between neighbors. Of the $4\cdot3^k$ raw states,
the singlet space keeps: 
\begin{equation}
\Dloc_k=\underbrace{\Motz_k}_{\Nop=0}+\underbrace{(\Motz_{k+1}-\Motz_k)}_{\Nop=1}
  +\underbrace{\Motz_k}_{\Nop=2}=\Motz_{k+1}+\Motz_k ,\qquad
  \Motz_n=1,1,2,4,9,21,51,127,\dots,
  \label{eq:blocks}
\end{equation}
where $\Motz_n$ are the \emph{Motzkin numbers}~\cite{Motzkin1948,Donaghey1977,Jha:2026magic2d}: an empty or
doubly occupied site is a color singlet and needs singlet rishons, a singly occupied one needs
rishons of total spin $\half$ since $\mathbf{2} \otimes \mathbf{2} = \textbf{3} \oplus \mathbf{1}$. Equation~\eqref{eq:blocks} reproduces the $(1{+}1)$-dimensional value $\Dloc_2 = M_2 + M_3 = 2 + 4 = 6$~\cite{Jha:2026ror} and the $(2{+}1)$D values~\cite{Cataldi2024}, and gives $13$, $30$,
$72$, and $178$ states for corner, edge, face, and bulk sites in three dimensions (a bulk site splits
as $178=51+76+51$ corresponding to $\mathbf{N} = 0, 1, 2$). We provide more details in Appendix~\ref{app:dressed}.
A qubit encoding needs $4$, $5$, $7$, and $8$ qubits for these sites, a total of $384$ qubits on the open $4^3$ lattice.\footnote{The count is as follows: $N_{\rm q}=8\cdot4+20\sum_i a_i+14\sum_{i<j}a_ia_j+8\,a_xa_ya_z$  
where $a_i=L_i-2$ is the number of interior sites along axis $i=x,y,z$. For $a_i=2$, as here, we have $32 + 20 \times (2+2+2) + 14 \times (4+4+4) + 64 = 384$.} With the link constraint and restricting to the zero-baryon sector, we have $77061$ states on $2^3$ and $2.2\times10^{64}$ on $4^3$, about the dimension of the Hilbert space of $214$ qubits. 

\subsection{Dressed-site Hamiltonian}\label{sec:ham}
In terms of operators within the dressed sites---the matter number $\Nop_{\bm x}$, the electric
Casimir $\Gammaop_{\bm x}=\half\sum_{\ell\ni\bm x}\hat T^2_{\bm x,\ell}$, the arrival operators
$\hat Q^\dagger_{\bm x,\ell}=\sum_c\psi^\dagger_{\bm x,c}\hat\zeta_{\bm x,\ell,c}$, and the
corner operators $\hat C^{(\ell,\ell')}_{\bm x}=\sum_c\hat\zeta_{\bm x,\ell,c}\hat\zeta^\dagger_{\bm
x,\ell',c}$, all SU(2) scalars (they carry no free color index), Eq.~\eqref{eq:HKS} can be written as:  
\begin{align}
  \mathbf{H} =\;& m\sum_{\bm x}s(\bm x)\,\Nop_{\bm x}
       +\frac{\gtwo}{2}\sum_{\bm x}\Gammaop_{\bm x} - \Big[it\sum_{\bm x,\mu}\eta_\mu(\bm x)\,
       \hat Q^{\dagger}_{\bm x,+\mu}\hat Q_{\bm x+\hat\mu,-\mu}+\text{H.c.}\Big] -\frac{1}{2\gtwo}\sum_{\bm x}\sum_{(\mu\nu)}
       \big(\plaq^{\,\mu\nu}_{\bm x}+\text{H.c.}\big)
       \nonumber\\
   &+\lambda_{\rm p}\sum_{\bm x,\mu}\big(\hat T^2_{\bm x,+\mu}
       -\hat T^2_{\bm x+\hat\mu,-\mu}\big)^2 ,
  \label{eq:H}
\end{align}
with $(\mu\nu)\in\{xy,yz,zx\}$ and the plaquette
\begin{equation}
  \plaq^{\,\mu\nu}_{\bm x}=
  -\,\hat C^{(+\mu,+\nu)}_{\bm x}\,
  \hat C^{(+\nu,-\mu)}_{\bm x+\hat\mu}\,
  \hat C^{(-\mu,-\nu)}_{\bm x+\hat\mu+\hat\nu}\,
  \hat C^{(-\nu,+\mu)}_{\bm x+\hat\nu}.
  \label{eq:plaq}
\end{equation}
The overall minus sign is explained in Appendix~\ref{app:plaq}. 
We show the derivation of Eqs.~\eqref{eq:H} and~\eqref{eq:plaq} in Appendix~\ref{app:derivation}. 
With the rishon normalization of Ref.~\cite{Cataldi2024}, $\mathrm{Re}\,\plaq\equiv\half(\plaq+\plaq^\dagger)$
has spectrum $[-1,1]$ on a single plaquette. The last term of Eq.~\eqref{eq:H} enforces the link
constraint, and we refer to it as the \emph{penalty term}.  It vanishes on physical states and commutes with every other term, so it is a pure penalty;
the converged energy does not depend on $\lambda_{\rm p}$, and we use $\lambda_{\rm p}=8$ throughout the paper.  On the open $4^3$ lattice, with $\Nlink=144$ links and $\Nplaq=108$ plaquettes, Eq.~\eqref{eq:H} has a total of $1064$ terms.

\subsection{Zero-baryon sector}\label{sec:u1} Every term of Eq.~\eqref{eq:H} conserves $\Ntot=\sum_{\bm x}\Nop_{\bm x}$. The bare staggered vacuum has the even sublattice empty and the odd one doubly occupied, and we work in the baryon number $B=(\Ntot-V)/2=0$ sector. $U(1)$-symmetric tensors~\cite{Singh2011} generated by $\Nop$ impose
the zero-baryon sector exactly and block-diagonalize every tensor, each site splitting as in
Eq.~\eqref{eq:blocks}. On a cube, the three axes are equivalent. The electric and magnetic terms sum over all links and plaquettes with equal weights, and $s(\bm x)$ depends only on $x+y+z$, so these terms and the mass term do not change under a permutation of the axes. Only the staggered phases $\eta_\mu$ of the hopping change, and since their product around every plaquette stays $-1$ (Appendix~\ref{app:staggered}), a site-dependent sign change of the fermion fields undoes the change. In the non-degenerate exact ground state, orientation-resolved observables
such as $\Bdens_{xy}$, $\Bdens_{yz}$, and $\Bdens_{zx}$ must therefore agree, and their spread
measures the error of a network that breaks the cubic symmetry (Table~\ref{tab:data}). Exact diagonalization confirms this on the $2 \times 2 \times 2$ lattice. 

\subsection{Tree tensor networks and the central cut}\label{sec:ttn}
We represent the ground state as a binary TTN~\cite{Shi2006,Tagliacozzo2009,Gerster2014,Silvi2019}
whose leaves are the dressed sites. Three-leg tensors merge pairs of subtrees over $\log_2V-1$
layers, and every virtual bond keeps at most $\chi$ states. The tree is fixed by which sites lie
below each tensor. We order the sites along a three-dimensional Hilbert
curve~\cite{Skilling2004} [Fig.~\ref{fig:lattice}(b)] and use \texttt{qtealeaves}~\cite{QTea} 
to build the TTN. On a $4^3$ lattice, the layers group the sites into pairs, $2\times2$ squares, $2^3$ cubes,
16-site blocks, and two halves. The root bond (shown by red dashed lines in Fig.~\ref{fig:ttntree})
cuts the cube into the halves $z\le1$ and $z\ge2$ through the $L^2=16$ links along the $z$ direction. As noted in Sec.~\ref{sec:intro}, the entanglement of a gapped ground state across a cut is conjectured to grow with its area~\cite{Eisert2010}, so the root bond needs $\chi\gtrsim2^{S}\sim e^{cL^2}$, and no ordering of the sites removes the $L^2$ from the exponent. In the tree, however, lattice neighbors are at most $\mathcal O(\log V)$ tensors apart. A snake ordering cuts the root along the same plane but groups the sites differently, and at equal $\chi$ it gives a higher ground-state energy than the Hilbert-curve ordering that we use.

\section{Observables}\label{sec:obs}

All observables are ground-state expectation values in the zero-baryon sector. The densities are normalized by the
number of sites $V$, links $\Nlink$, or plaquettes $\Nplaq$ of the open lattice.

\subsection{Energy terms and a numerical test between couplings}\label{sec:gauge}\label{sec:energy}
We split the energy into the terms of Eq.~\eqref{eq:H} as: 
\begin{equation}
  E=E_m+E_E+E_{\rm hop}+E_B+E_{\rm pen},
  \label{eq:decomp}
\end{equation}
and measure each on the saved state of every run; $E_{\rm pen}$ vanishes at convergence. The
couplings enter only as prefactors, $m$ of the mass term, $\gtwo$ of the electric term, and $1/\gtwo$
of the magnetic term, so by the Hellmann--Feynman theorem~\cite{Feynman1939}: 
\begin{equation}
  \frac{\partial E}{\partial m}=\frac{E_m}{m},\qquad
  \gtwo\frac{\partial E}{\partial\gtwo}=E_E-E_B .
  \label{eq:HF}
\end{equation}
This lets us check the numerical results --- it detects a run that has missed a better state, although it cannot prove that a state is optimal. Let us write $\mathbf{H}(g)=\mathbf{H}_0+\gtwo\mathbf{H}_E+\mathbf{H}_B/\gtwo$, where $\mathbf{H}_0$ holds the mass,
hopping, and penalty terms, $\mathbf{H}_E=\tfrac12\sum_{\bm x}\Gammaop_{\bm x}$, and
$\mathbf{H}_B=-\tfrac12\sum(\plaq+\plaq^\dagger)$. Let $\psi_i$ be the state found at
coupling $g_i$, with energy $E_i$ and terms $E_{E,i}=g_i^2\langle\mathbf{H}_E\rangle_i$
and $E_{B,i}=\langle\mathbf{H}_B\rangle_i/g_i^2$. Its energy at another coupling $g_j$
follows in three steps:
\begin{equation}
  \begin{aligned}
  \langle\psi_i|\mathbf{H}(g_j)|\psi_i\rangle
  &=\langle \mathbf{H}_0 \rangle_i+g_j^2\langle\mathbf{H}_E\rangle_i
      +\frac{\langle\mathbf{H}_B\rangle_i}{g_j^2}\\
  &=E_i+\Big(\frac{g_j^2}{g_i^2}-1\Big)E_{E,i}
      +\Big(\frac{g_i^2}{g_j^2}-1\Big)E_{B,i}\\
  &\ge E_\chi(g_j).
  \end{aligned}
  \label{eq:tangent}
\end{equation}
The first line evaluates $\mathbf{H}(g_j)$ in the state $\psi_i$. The second replaces the three expectation values by energies measured at $g_i$:
$\langle\mathbf{H}_0\rangle_i=E_i-E_{E,i}-E_{B,i}$, $\langle\mathbf{H}_E\rangle_i=E_{E,i}/g_i^2$, and $\langle\mathbf{H}_B\rangle_i=g_i^2E_{B,i}$.
The third is the variational principle: $E_\chi(g_j)$ is the lowest energy that any
tree network of bond dimension $\chi$ can reach at $g_j$, and for $\chi\ge\chi_i$ the
state $\psi_i$ is one such network, so its energy cannot be lower.
Equation~\eqref{eq:tangent} gives a test of every run. If the run at $g_j$
ends at an energy above the left-hand side for some $\psi_i$ of equal or smaller bond
dimension, it has \emph{missed} a better state. The inequality holds for any two couplings,
but the test is sharp only when they are close. 
Consider an example from a finished $\chi=64$ computation (Table~\ref{tab:data}). The state found at
$g_i=0.9$ has $E_i=-104.641$, $E_{E,i}=6.422$, and $E_{B,i}=-28.69$.
At $g_j=1$ the two factors in Eq.~\eqref{eq:tangent} are $g_j^2/g_i^2-1=0.2346$ and
$g_i^2/g_j^2-1=-0.19$, so the energy of this state at $g=1$ is $-97.683$.
Our $\chi=64$ run at $g=1$ ends at $-98.092$, below this value, and passes the test.
A run that ends above such a value has missed a better state, and we restart it from the
neighboring state. In this paper, we apply this test between neighboring couplings and find no violation.

\subsection{Electric, magnetic, and matter densities}\label{sec:elec}\label{sec:mag}\label{sec:matter}
By Eq.~\eqref{eq:E2} a link is either empty or carries one unit of flux, and
$\mathbf{E^2} _{\bm x,\mu}=\frac34\hat n_{\bm x,+\mu}$. The \emph{electric density} is the fraction of
flux-carrying links: 
\begin{equation}
  \Edens=\frac{1}{\Nlink}\sum_{\bm x,\mu}\langle\hat n_{\bm x,+\mu}\rangle
     =\frac{4}{3\Nlink}\sum_{\bm x,\mu}\langle\mathbf{E^2} _{\bm x,\mu}\rangle
     =\frac{8\,E_E}{3\gtwo\,\Nlink}\in[0,1],
  \label{eq:fE}
\end{equation}
and measures the density of color strings. The last step uses $\sum_{\bm x}\Gammaop_{\bm
x}=\sum_{\bm x,\mu}\mathbf{E^2} _{\bm x,\mu}$: on physical states both ends of a link carry the same
Casimir [Eq.~\eqref{eq:E2}], and $\Gammaop_{\bm x}$ takes half of each link that ends at $\bm x$, so
$E_E=\frac{\gtwo}{2}\sum_{\bm x,\mu}\langle\mathbf{E^2} _{\bm x,\mu}\rangle$. The \emph{magnetic density} is the plaquette expectation value:
\begin{equation}
  \Bdens_{\mu\nu}=\frac{1}{2\Nplaq^{\mu\nu}}\sum_{\bm x}
  \big\langle\plaq^{\,\mu\nu}_{\bm x}+\plaq^{\,\mu\nu\dagger}_{\bm x}\big\rangle ,
  \label{eq:plaqexp}
\end{equation}
with $\Bdens$ the average over orientations, so that $E_B=-\Nplaq\Bdens/\gtwo$. In the strong-coupling
vacuum every link is empty, and $\mathrm{Re}\,\plaq$ turns it into an orthogonal state with a flux
loop around the plaquette, so $\Bdens=0$ at $g=\infty$. At large $g$ the magnetic term mixes each
loop into the vacuum with amplitude $c_{\rm l}=2/(3g^4)$ (Appendix~\ref{app:cmcl}), and
$\Bdens\simeq2c_{\rm l}=4/(3g^4)$, independent of $m$ and of the lattice. Toward weak coupling
$\Bdens$ grows but it stays well below one. The staggered \emph{particle density}
counts quarks on even sites and antiquarks, holes in the doubly occupied state, on odd sites: 
\begin{equation}
  \rho=\frac1V\sum_{\bm x}\Big[\tfrac{1+s(\bm x)}{2}\langle\Nop_{\bm x}\rangle
       +\tfrac{1-s(\bm x)}{2}\big(2-\langle\Nop_{\bm x}\rangle\big)\Big]=1+\frac{E_m}{mV}.
  \label{eq:rho}
\end{equation}
It vanishes in the bare vacuum and is, up to a constant, the staggered chiral condensate.

\subsection{Entanglement and nonlocal magic}\label{sec:qi}\label{sec:ent}\label{sec:magic}

At the root bond, which carries the central cut, the state has the Schmidt form
$\ket{\psi}=\sum_{\alpha=1}^{\chi_{\rm cut}}s_\alpha\ket{\alpha}_A\ket{\alpha}_B$, and we record the
entanglement entropy $S=-\sum_\alpha s_\alpha^2\log_2s_\alpha^2$ in bits. The total fermion number
$\Ntot=\Nop_A+\Nop_B$ is fixed, but its split between the halves is not, so the reduced density
matrix is block diagonal, $\rho_A=\bigoplus_Q p_Q\,\rho_A^{(Q)}$, with $p_Q$ the probability of
finding $N_A=Q$. The entropy then splits into two parts~\cite{Goldstein2018,Xavier2018}: 
\begin{equation}
  S=\underbrace{-\sum_Q p_Q\log_2p_Q}_{\textstyle S_{\rm num}}
   +\underbrace{\sum_Q p_Q\,S\big(\rho_A^{(Q)}\big)}_{\textstyle S_{\rm conf}=S_{\rm ch}+S_0} .
  \label{eq:Ssplit}
\end{equation}
The number entropy $S_{\rm num}$ measures how uncertain the fermion number of half $A$ is, and the
configurational entropy $S_{\rm conf}$  measures how uncertain the arrangement is once that number is known. We split the latter into the charged-sector entropy $S_{\rm ch}$, from the blocks with $Q\ne V/2$, and the
neutral-sector entropy $S_0$, from the block $Q=V/2$.
In the bare vacuum, which is the ground state for $g\to\infty$, we have $N_A=V/2=32$. At finite $g$, the
ground state also has weight at $N_A\ne V/2$, and at strong coupling this weight, from mesons across
the cut, gives most of $S$. A meson whose quark and antiquark sit on opposite sides of the cut moves one fermion across it and shifts $N_A$ by
one, which contributes to $S_{\rm num}$; where along the cut it sits contributes to $S_{\rm ch}$. A
flux loop through the cut moves no fermion, leaves $N_A=V/2$, and contributes only to $S_0$. The
$\chi=256$ states keep $Q=29,\dots,35$. Since $p_Q=p_{V-Q}$ in the exact ground state, a vanishing
number entropy puts all weight in $Q=V/2$ and also removes the charged-sector entropy. Every Schmidt
vector of the tree carries a definite $N_A$, so all three parts follow from the sectors of the root
bond (Table~\ref{tab:sectors}). In addition to the entanglement entropy, we also compute \emph{magic} observables. For a pure state of $n$ qubits the $2$-SRE is~\cite{Leone2022}: 
\begin{equation}
  \Mtwo=-\log_2\Big(2^{-n}\sum_{P\in\{I,X,Y,Z\}^{\otimes n}}\braket{\psi|P|\psi}^4\Big),
  \label{eq:M2}
\end{equation}
which vanishes if and only if $\ket{\psi}$ is a stabilizer state. A \emph{dressed} site must be embedded in qubits before Eq.~\eqref{eq:M2} applies, and both the embedding and the basis inside the singlet space are
conventions that a general, non-Clifford unitary changes, so the total $\Mtwo$ of a gauge-theory
state depends on its encoding. The nonlocal magic of a bipartition~\cite{White2021,Cao2024},
\begin{equation}
  \MNLex(A|B)=\min_{U_A,\,U_B}\Mtwo\big[(U_A\otimes U_B)\ket{\psi}\big],
  \label{eq:MNL}
\end{equation}
does not: it is invariant under all local basis changes and depends only on the Schmidt
coefficients. We evaluate the $2$-SRE of the reference state on $2\lceil\log_2\chi_{\rm cut}\rceil$ qubits,  
\begin{equation}
\ket{\widetilde\psi}=\sum_{\alpha}s_\alpha\ket{\alpha}\ket{\alpha}, 
  \label{eq:ref}
\end{equation}
where the $s_\alpha$ are sorted in decreasing order. 
Computing $\MNLex$ is difficult in practice, and therefore there has been a lot of work to bound it
from below and above. In general, $\Mtwo(\ket{\widetilde\psi})\ge\MNLex$, with equality for Schmidt rank at most six~\cite{Qian2025,Sierant:2026lvg}.
In this paper, we report $\MNL\equiv\Mtwo(\ket{\widetilde\psi})$, the reference-state upper bound, and keep $\MNLex$ for the exact nonlocal magic of Eq.~\eqref{eq:MNL}. From below, the anti-flatness $F=\Tr\rho_A^3-(\Tr\rho_A^2)^2$ of the spectrum bounds the nonlocal magic~\cite{Tirrito2024,Cao2024,Jha:2026magic2d,Liu:2026twg}:
\begin{equation}
  -\log_2(1-4F)\le\MNLex(A|B)\le\MNL ,
  \label{eq:sandwich}
\end{equation}
where $F$, related to the variance of the Schmidt weights, obeys $F<27/256$~\cite{Jha:2026magic2d}, so $-\log_2(1-4F)<\log_2(64/37)\approx0.79$ bits for any state. For every pure state also $\MNL-4\le\MNLex$~\cite{Sierant:2026lvg,Jha:2026magic2d}, which is the stronger lower bound only when $\MNL>4+\log_2(64/37)\approx4.79$; all our states have $\MNL<1.9$. Table~\ref{tab:data} also lists the
charge-resolved anti-flatness $4F_{U(1)}$, with $F_{U(1)}=\sum_Qp_Q^2F(\rho_A^{(Q)})$. 

\section{Results}\label{sec:results}

\begin{figure}[t]
  \centering
  \includegraphics[width=0.9\textwidth]{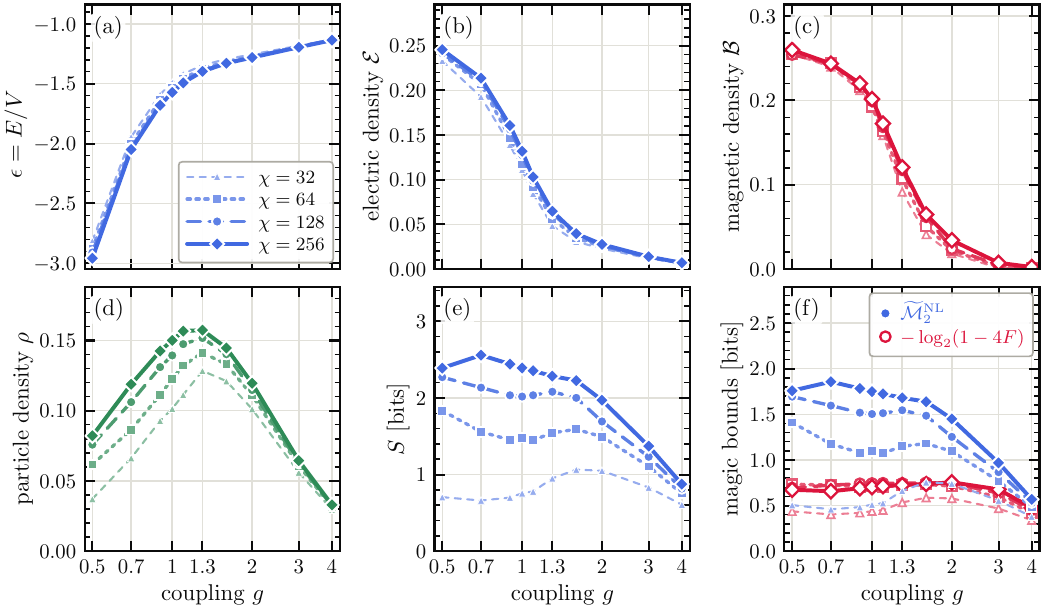}
  \caption{Ground state of the $4^3$ lattice versus $g$ ($m=1$). (a)~Ground state energy density $\epsilon=E/V$,
  (b)~electric density $\Edens$, (c)~magnetic density $\Bdens$, (d)~particle density $\rho$,
  (e)~entanglement entropy $S$, and (f)~$\MNL$ (closed markers) and the lower bound $-\log_2(1-4F)$~\cite{Jha:2026magic2d} on the nonlocal magic (open markers) at the central cut. In all panels the shade darkens with increasing $\chi$, as in the key of panel (a), and each $\chi$ has its own marker: triangles ($32$), squares ($64$), circles ($128$), and diamonds ($256$). The plotted data and some other observables are collected in Table~\ref{tab:data}.}
  \label{fig:scan}
\end{figure}

The largest lattice we consider in this work is an open $4^3$ lattice. Figure~\ref{fig:scan} shows its ground state observables across the crossover, and Table~\ref{tab:data} lists the data. In
Sec.~\ref{sec:setup}, we discuss the basic numerical setup. Then, in Sec.~\ref{sec:entres}, we discuss entanglement and magic related results. In Sec.~\ref{sec:mesonloop}, we comment on the plaquette observable and discuss the meson-loop crossover. We also discuss how this is captured by the broad maximum of particle density between $g=1.1$ and $1.3$. 
Then in Sec.~\ref{sec:loops}, we compare our results to some previous works in the pure gauge limit. 

\subsection{\label{sec:setup}Numerical setup}
\begin{figure}[t]
  \centering
  \includegraphics[width=0.88\textwidth]{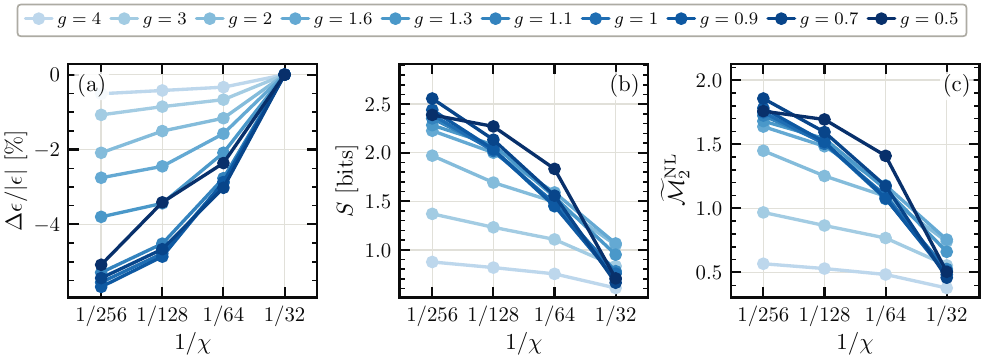}
  \caption{Bond-dimension convergence on the $4^3$ lattice versus $1/\chi$. (a)~change of the ground state energy density relative to $\chi=32$, (b)~$S$, (c)~$\MNL$. The shade of blue gives $g$, from lightest
  ($g=4$) to darkest ($g=0.5$).}
  \label{fig:conv}
\end{figure}

In our calculations, we set $m=1$ and $t=1/2$ in Eq.~\eqref{eq:HKS}. Besides an $8\times1\times1$ test lattice, we consider three kinds of lattice: the single-plaquette lattices 
$2{\times}2{\times}1$, $1{\times}2{\times}2$, and $2{\times}1{\times}2$;
$2^3$, the smallest three-dimensional lattice; and $4^3$.
All lattices except $4^3$ are small enough for exact diagonalization (ED). For $4^3$, we use TTNs
at $\chi=32$, $64$, $128$, and $256$ at ten couplings ranging from $g=4$ to $0.5$ (the computational cost is given in Table~\ref{tab:cost}). The spectra of the Hamiltonian on the three single-plaquette lattices agree, which confirms the symmetry under axis permutations and checks all plaquette orientations and 
hopping directions. On an $8 \times 1 \times 1$ lattice, 
we also checked that the $U(1)$-symmetric TTN reproduces the ED energy to 
$5\times10^{-14}$ and the ED state to fidelity error of 
$2.5\times10^{-9}$, so imposing the $U(1)$ symmetry 
as done in this work introduces no issue, since the ground state lies in 
that sector for all the lattices considered in this work. 
On $2^3$ at $g=1$, the TTN with $\chi=64$ ends $0.28\%$ above the exact energy. A $U(1)$-conserving
matrix-product state (MPS)~\cite{White1992,Hauschild2018}, run independently, ends
$0.41\%$ above the exact energy even at $\chi=96$, so the TTN does better than the
MPS already on this small lattice. On $4^3$ the energy is variational and falls monotonically with $\chi$, by at most $2\%$ at the last
doubling (Fig.~\ref{fig:conv}, Table~\ref{tab:chi}). $S$ and $\MNL$ still grow by up to $\sim 20\%$ from $\chi=128$ to $256$, far more than the energy changes. At $g\ge2$ and at $g=0.5$, the $\chi=256$ states cut down to $\chi=128$ have lower energies than our $\chi=128$ runs, so the $\chi=128$ points there lie above the optimum at their $\chi$.  The runs at $\chi\ge128$ were practical only on GPUs, using the symmetric GPU backend \texttt{qredtea}
of \texttt{qtealeaves}~\cite{QTea}: a $\chi=256$ state took $19$ GPU-hours on average, whereas a $\chi=64$
state already took $111$ CPU core-hours (Table~\ref{tab:cost}), and scaling the latter by the $\chi^4$
cost of the tree gives roughly $28500$ core-hours per $\chi=256$ state. GPUs speed up the large tensor contractions that dominate the cost and improve its scaling with the bond dimension, as also found earlier for tensor renormalization group computations~\cite{Jha:2023bpn}. Any classical computation of lattice gauge theories in higher dimensions must use GPU acceleration to enable computations at large bond dimensions.

\begin{table}[t]
\caption{Change at each doubling of the bond dimension, $\chi=a\to b=2a$ ($4^3$ lattice, $m=1$): the fall
$|\Delta E_{a\to b}/E_{\chi=a}|$ of the energy with $\Delta E_{a\to b}=E_{\chi=b}-E_{\chi=a}$ in $\%$, and the relative change of $S$ and $\MNL$ in $\%$. $\MNL$ changes more than $S$ at the first doubling, and about as much or slightly less at the last.}
\label{tab:chi}
\centering
\IfFileExists{tab_chi.tex}{\footnotesize\setlength{\tabcolsep}{3.5pt}\begin{adjustbox}{max width=\textwidth}\begin{tabular}{cccccccccc}
\toprule
& \multicolumn{3}{c}{Decrease in $E$ [\%]} & \multicolumn{3}{c}{Increase in $S$ [\%]} & \multicolumn{3}{c}{Increase in $\widetilde{\mathcal{M}}_2^{\rm NL}$ [\%]}\\
\cmidrule(lr){2-4}\cmidrule(lr){5-7}\cmidrule(lr){8-10}
$g$ & $32\to64$ & $64\to128$ & $128\to256$ & $32\to64$ & $64\to128$ & $128\to256$ & $32\to64$ & $64\to128$ & $128\to256$\\
\midrule
$4$ & $0.3$ & $0.1$ & $0.1$ & $24$ & $9$ & $7$ & $28$ & $10$ & $7$\\
$3$ & $0.7$ & $0.2$ & $0.2$ & $33$ & $11$ & $11$ & $38$ & $13$ & $12$\\
$2$ & $1$ & $0.3$ & $0.6$ & $42$ & $13$ & $16$ & $48$ & $14$ & $16$\\
$1.6$ & $2$ & $0.9$ & $0.3$ & $49$ & $26$ & $11$ & $56$ & $26$ & $10$\\
$1.3$ & $2$ & $1$ & $0.3$ & $63$ & $35$ & $10$ & $74$ & $34$ & $9$\\
$1.1$ & $3$ & $2$ & $0.7$ & $86$ & $41$ & $16$ & $104$ & $41$ & $14$\\
$1$ & $3$ & $2$ & $0.7$ & $96$ & $36$ & $19$ & $115$ & $37$ & $16$\\
$0.9$ & $3$ & $2$ & $0.8$ & $108$ & $40$ & $20$ & $123$ & $41$ & $17$\\
$0.7$ & $3$ & $2$ & $0.7$ & $136$ & $37$ & $20$ & $156$ & $36$ & $16$\\
$0.5$ & $2$ & $1$ & $2$ & $160$ & $24$ & $5$ & $179$ & $20$ & $4$\\
\bottomrule
\end{tabular}
\end{adjustbox}}{\placeholder{2.0cm}{Table~\ref{tab:chi} placeholder (\texttt{tab\_chi.tex}).}}
\end{table}

\subsection{Entanglement and nonlocal magic}\label{sec:entres}
$S$ and $\MNL$ grow from strong coupling toward the crossover, as in one and two
dimensions~\cite{Jha:2026ror,Jha:2026magic2d}. At $\chi=128$, $S$ is nearly flat around $g=1$, with a
shallow minimum; at $\chi=256$ the minimum is gone (Fig.~\ref{fig:scan}). At $\chi=256$ both lie lower at
$g=0.5$ than at $g=0.7$. $S$ grows far less from $\chi=128$ to $256$ at $g=0.5$ than at $g=0.7$ (Table~\ref{tab:chi}), and the $g=0.5$ state is probably the least converged. The exact $2^3$ entropy also turns over below $g=0.7$ (Table~\ref{tab:ed222}), so a lower $S$ at $g=0.5$ need not be an error; larger $\chi$ is required. The split of Eq.~\eqref{eq:Ssplit} by the charge sectors of the root bond (Table~\ref{tab:sectors})
indicates that the flat region is an artifact of the tree. A fermion hopping across the cut changes
$N_B$ by one, while a flux loop on a plaquette that straddles the cut puts flux on two cut links and
leaves $N_B$ unchanged.  The neutral sector, which holds the loops through the cut, carries little
entanglement even at $\chi=256$, and most of the Schmidt states added from $\chi=128$ to $256$ go
to the charged sectors. Our prepared TTN ground states therefore give little weight to flux loops through the
cut.
\begin{table}[t]
\caption{Exact ground state of $2^3$ ($m=1$, zero-baryon sector, $77061$ states) using ED for different couplings. The central cut crosses $4$ links as shown in Fig.~\ref{fig:blocks_22}. $S=S_{\rm num}+S_{\rm ch}+S_0$: number entropy, and entanglement inside the charged and the neutral sectors [Eq.~\eqref{eq:Ssplit}]. $\MNL$ from the
leading $512$ Schmidt values. The last four
columns follow the two channels of Sec.~\ref{sec:mesonloop}, using the blocks of the Schmidt decomposition labeled by $N_A$ and the flux pattern on the four cut links: the vacuum block, the meson blocks, and the loop blocks
($N_A=4$, two neighboring flux-carrying cut links; these also hold meson pairs,
Appendix~\ref{app:cmcl}). $s_{\rm m}/s_0$ and $s_{\rm l}/s_0$ are the largest Schmidt value of a meson
and a loop block relative to that of the vacuum block; $w_{\rm m}$ and $w_{\rm l}$ are the total weights
of all meson and all loop blocks. The vacuum block and the other flux patterns hold the rest, so
$w_{\rm m}+w_{\rm l}<1$.}
\label{tab:ed222}\label{tab:channels}
\centering
\footnotesize
\setlength{\tabcolsep}{3.0pt}
\IfFileExists{tab_2x2x2.tex}{\begin{adjustbox}{max width=\textwidth}\begin{tabular}{c@{\hspace{8pt}}cccc@{\hspace{8pt}}cc@{\hspace{8pt}}cc@{\hspace{8pt}}cccc}
\toprule
$g$ & $S$ & $S_{\rm num}$ & $S_{\rm ch}$ & $S_0$ & $\MNL$ & $-\log_2(1-4F)$ & $\Bdens$ & $\rho$ & $s_{\rm m}/s_0$ & $s_{\rm l}/s_0$ & $w_{\rm m}$ & $w_{\rm l}$\\
\midrule
$4$ & $0.266$ & $0.232$ & $0.031$ & $0.004$ & $0.174$ & $0.167$ & $0.0052$ & $0.0237$ & $0.087$ & $0.008$ & $0.029$ & $0.0003$\\
$3$ & $0.487$ & $0.406$ & $0.064$ & $0.017$ & $0.351$ & $0.322$ & $0.0160$ & $0.0490$ & $0.126$ & $0.016$ & $0.059$ & $0.0012$\\
$2$ & $0.911$ & $0.673$ & $0.134$ & $0.104$ & $0.700$ & $0.558$ & $0.0746$ & $0.0993$ & $0.180$ & $0.043$ & $0.114$ & $0.0095$\\
$1.6$ & $1.272$ & $0.785$ & $0.193$ & $0.294$ & $0.976$ & $0.670$ & $0.1622$ & $0.1258$ & $0.204$ & $0.092$ & $0.138$ & $0.0329$\\
$1.3$ & $1.838$ & $0.843$ & $0.281$ & $0.714$ & $1.406$ & $0.716$ & $0.2935$ & $0.1419$ & $0.218$ & $0.177$ & $0.146$ & $0.0983$\\
$1.1$ & $2.433$ & $0.846$ & $0.367$ & $1.221$ & $1.746$ & $0.587$ & $0.4034$ & $0.1440$ & $0.222$ & $0.268$ & $0.136$ & $0.1873$\\
$1$ & $2.758$ & $0.830$ & $0.407$ & $1.522$ & $1.815$ & $0.462$ & $0.4529$ & $0.1404$ & $0.221$ & $0.321$ & $0.126$ & $0.2397$\\
$0.9$ & $3.050$ & $0.800$ & $0.433$ & $1.817$ & $1.810$ & $0.335$ & $0.4924$ & $0.1332$ & $0.218$ & $0.376$ & $0.112$ & $0.2888$\\
$0.7$ & $3.377$ & $0.693$ & $0.415$ & $2.269$ & $1.470$ & $0.165$ & $0.5381$ & $0.1075$ & $0.201$ & $0.475$ & $0.082$ & $0.3598$\\
$0.5$ & $3.321$ & $0.497$ & $0.286$ & $2.537$ & $1.043$ & $0.104$ & $0.5592$ & $0.0666$ & $0.161$ & $0.537$ & $0.050$ & $0.4019$\\
\bottomrule
\end{tabular}
\end{adjustbox}}{\placeholder{3cm}{Table~\ref{tab:ed222} placeholder (\texttt{tab\_2x2x2.tex}).}}
\end{table}
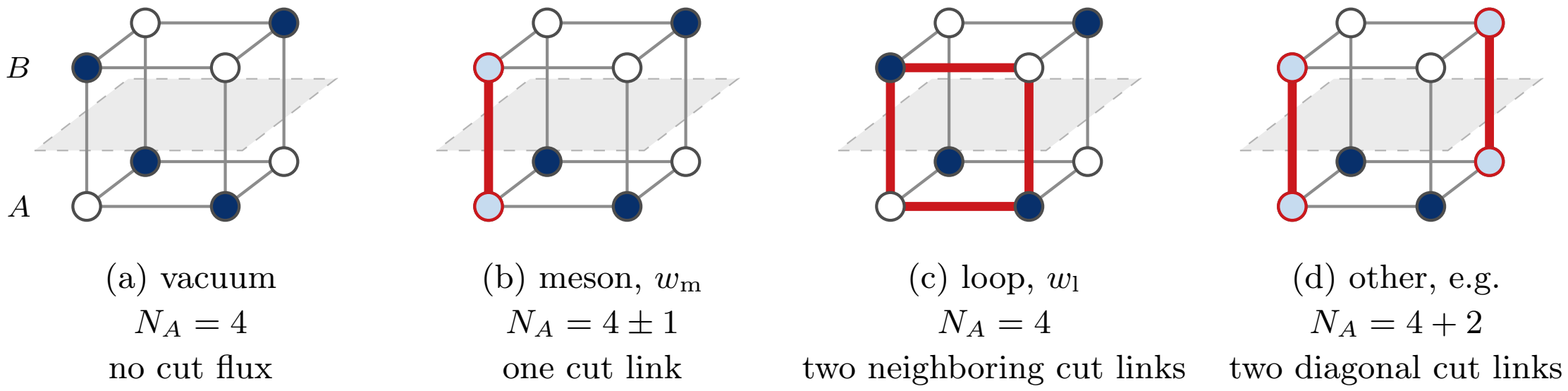
\begin{figure}[t]
\centering
\begin{tikzpicture}[x={(1.3cm,0cm)},y={(0.55cm,0.42cm)},z={(0cm,1.3cm)},
    lnk/.style={black!45,thick},
    flux/.style={fRed,line width=2.4pt,line cap=round},
    ev/.style={circle,draw=black!70,thick,fill=white,minimum size=2.6mm,inner sep=0pt},
    od/.style={circle,draw=black!70,thick,fill=fDark,minimum size=2.6mm,inner sep=0pt},
    one/.style={circle,draw=fRed,thick,fill=fLight,minimum size=2.6mm,inner sep=0pt},
    blab/.style={font=\footnotesize,align=center,anchor=north}]
  \newcommand{\cube}{%
    \fill[black!8] (-0.25,-0.3,0.5) -- (1.25,-0.3,0.5) -- (1.25,1.3,0.5) -- (-0.25,1.3,0.5) -- cycle;
    \draw[black!30,dashed] (-0.25,-0.3,0.5) -- (1.25,-0.3,0.5) -- (1.25,1.3,0.5) -- (-0.25,1.3,0.5) -- cycle;
    \foreach \y in {0,1}{\foreach \z in {0,1}{\draw[lnk] (0,\y,\z) -- (1,\y,\z);}}
    \foreach \x in {0,1}{\foreach \z in {0,1}{\draw[lnk] (\x,0,\z) -- (\x,1,\z);}}
    \foreach \x in {0,1}{\foreach \y in {0,1}{\draw[lnk] (\x,\y,0) -- (\x,\y,1);}}}
  \newcommand{\sites}{%
    \foreach \x in {0,1}{\foreach \y in {0,1}{\foreach \z in {0,1}{%
      \pgfmathtruncatemacro{\p}{mod(\x+\y+\z,2)}
      \ifnum\p=0 \node[ev] at (\x,\y,\z) {};\else \node[od] at (\x,\y,\z) {};\fi}}}}
  \begin{scope}
    \cube\sites
    \node[font=\scriptsize,anchor=east] at (-0.3,0,0) {$A$};
    \node[font=\scriptsize,anchor=east] at (-0.3,0,1) {$B$};
    \node[blab] at (0.75,0,-0.3) {(a) vacuum\\$N_A=4$\\no cut flux};
  \end{scope}
  \begin{scope}[shift={(2.9,0,0)}]
    \cube
    \draw[flux] (0,0,0) -- (0,0,1);
    \sites
    \node[one] at (0,0,0) {}; \node[one] at (0,0,1) {};
    \node[blab] at (0.75,0,-0.3) {(b) meson, $w_{\rm m}$\\$N_A=4\pm1$\\one cut link};
  \end{scope}
  \begin{scope}[shift={(5.8,0,0)}]
    \cube
    \draw[flux] (0,0,0) -- (1,0,0) -- (1,0,1) -- (0,0,1) -- cycle;
    \sites
    \node[blab] at (0.75,0,-0.3) {(c) loop, $w_{\rm l}$\\$N_A=4$\\two neighboring cut links};
  \end{scope}
  \begin{scope}[shift={(8.7,0,0)}]
    \cube
    \draw[flux] (0,0,0) -- (0,0,1);
    \draw[flux] (1,1,0) -- (1,1,1);
    \sites
    \node[one] at (0,0,0) {}; \node[one] at (0,0,1) {};
    \node[one] at (1,1,0) {}; \node[one] at (1,1,1) {};
    \node[blab] at (0.75,0,-0.3) {(d) other, e.g.\\$N_A=4+2$\\two diagonal cut links};
  \end{scope}
\end{tikzpicture}
\caption{\label{fig:blocks_22}Blocks of the Schmidt decomposition of the $2^3$ central cut (Table~\ref{tab:ed222}),
labeled by $N_A$ and the flux pattern on the four cut links (red: flux). The gray plane separates
half $A$ ($z=0$) from half $B$ ($z=1$). Open circles: empty even sites; filled: doubly occupied odd
sites; light: singly occupied sites. (a)~The vacuum block. (b)~A meson block: a fermion hops across
one cut link (here $N_A=5$). (c)~A loop block: flux on a plaquette that straddles the cut; meson pairs
on the same two links fall in the same block. (d)~One of the remaining blocks, here two mesons on
diagonal cut links. $w_{\rm m}$ and $w_{\rm l}$ sum the weights of all blocks of kinds (b) and (c), so
$w_{\rm m}+w_{\rm l}<1$.}
\label{fig:blocks}
\end{figure}
Table~\ref{tab:ed222} gives the exact ground state of $2^3$ for comparison. Its $S$ grows steadily
through the crossover, and below it the loops carry most of the entanglement: at $g\le1.1$, $S_0$
exceeds $S_{\rm num}+S_{\rm ch}$. On the $4^3$ lattice, $S_0$ stays small at every coupling, and at $g\le1.1$, $S$ lies below even the $2^3$ value, although the cut crosses sixteen links instead of four on the bigger lattice. For the $4^3$ results, $\MNL$ closely follows $S$. On $2^3$ the two separate: $\MNL$ is largest near $g=1$ and falls at weaker coupling because the spectrum flattens, while $S$ grows down to $g=0.7$. The lower bound
$-\log_2(1-4F)$ peaks at $g=1.3$. On the exact small lattice both bounds thus peak in the crossover,
which suggests that the nonlocal magic is largest there, as in $(1{+}1)$D and
$(2{+}1)$D~\cite{Jha:2026ror,Jha:2026magic2d}. Our $4^3$ states cannot settle whether the same happens
here, since $S$ and $\MNL$ still grow from $\chi=128$ to $256$.

\subsection[Plaquette and the change from meson- to flux-dominated behavior]{Plaquette and the change from meson- to flux-dominated behavior}\label{sec:mesonloop}\label{sec:plaq}
At strong coupling, the plaquette depends on $\chi$ more strongly than any other gauge observable. At $g\ge3$ it still
grows by about half from $\chi=128$ to $256$ while the energy barely changes, and its three
orientations, which must agree on a cube, still differ by tens of percent (Table~\ref{tab:data}).
Exact diagonalization of $2^3$ confirms the strong-coupling limit $g^4\Bdens\to4/3$ of
Sec.~\ref{sec:mag}. Our tree reaches less than half of this strong-coupling value, even at $\chi=256$ (Fig.~\ref{fig:loops}). 
On $4^3$ at $\chi=256$ the plaquette rises fastest between $g=1.1$ and $1$ (Table~\ref{tab:data}); on $2^3$, where we have exact results, it rises fastest between $g=1.3$ and $1.1$. The entanglement of a cut has two sources as shown in Fig.~\ref{fig:blocks_22} for the $2^3$ lattice. A \emph{meson} appears when the hopping term moves a fermion across a cut link, leaving a quark on one side and an antiquark on the other, joined by flux
on that link; it costs $2m+3\gtwo/8$. A \emph{flux loop} appears when the magnetic term acts on a
plaquette that straddles the cut; it puts flux on two neighboring cut links, moves no matter, and
costs $3\gtwo/2$. We describe this in more detail in Appendix~\ref{app:cmcl}. At strong coupling, first-order perturbation theory gives, for $t=\half$, their amplitudes relative
to the vacuum:
\begin{equation}
  c_{\rm m}=\frac{1/\sqrt2}{2m+3\gtwo/8},\qquad c_{\rm l}=\frac{2}{3g^4}.
  \label{eq:cmcl}
\end{equation}

A meson is suppressed as $1/\gtwo$ and a loop as $1/g^4$, so mesons carry the entanglement at strong
coupling. Toward weak coupling $c_{\rm m}$ levels off, because the mass gap remains when the flux
costs nothing, while $c_{\rm l}$ keeps growing; the two cross at $g=1.25$. The exact $2^3$ ground state follows this picture (Table~\ref{tab:ed222}). At strong coupling, its one-meson blocks agree with $c_{\rm m}$. The meson and loop amplitudes and the weights of their
blocks cross near $g\approx1.2$, and the entropies $S_{\rm num}$ and $S_0$ near $1.25$, close to the
perturbative estimate. Below the crossover ($g < 1.2$) the meson weight falls: a truncated link carries at most one flux quantum, so mesons and loops compete for the same links, and the ground state becomes a
superposition of many closed loops whose entanglement sits in the pattern of loops that pierce the
cut. On $2^3$ the Schmidt spectrum flattens across the same range, and the two bounds on the
nonlocal magic peak on either side of the change, the lower bound $-\log_2(1-4F)$ at $g=1.3$ and
$\MNL$ at $g=1$ (Table~\ref{tab:ed222}).
The particle density shows the same change. At strong coupling every particle sits in a meson, so
$\rho\simeq2\Nlink c_{\rm m}^2/V$.\footnote{To first order in the hopping, the ground state is
$\ket{\Omega}+c_{\rm m}\sum_\ell\ket{m_\ell}$, where $\ket{m_\ell}$ is the normalized state with
one meson on link $\ell$. Every link joins an even and an odd site, so the hopping can create a
meson on each of the $\Nlink$ links. These states are orthogonal, and each holds one quark and
one antiquark, which adds $2$ to $V\rho$. Hence $V\rho\simeq2\Nlink c_{\rm m}^2$.} Toward weak coupling the mesons give way to loops, which carry no matter,
and $\rho$ falls again. It peaks at $g=1.1$ on $2^3$ (Table~\ref{tab:ed222}) and at $g=1.3$ on
$4^3$ at every $\chi$ (Fig.~\ref{fig:scan}(d), Table~\ref{tab:data}), just slightly above the range $g=1.1$ to $1$ where the plaquette rises most steeply.

\subsection{Strong coupling: comparison with pure gauge theory}\label{sec:loops}

There are no Euclidean Monte Carlo results for the truncated Hamiltonian, Eq.~\eqref{eq:H}. With
quarks, it is not \emph{sign-free} in our dressed-site basis, at least on the $2^3$ lattice: there, no
change of the phases of the basis states makes it \emph{stoquastic}~\cite{Hastings:2020ubx}, and to our knowledge no sign-free
formulation of it is known. The closest reference is therefore the ground state of full SU(2) pure
gauge theory on a periodic $4^3$ lattice, computed with Green's-function Monte Carlo
(GFMC)~\cite{Chin:1985exact}, which works because the pure-gauge Hamiltonian is sign-free in the
group-element basis; the variational states of Ref.~\cite{Spriggs:2025sea} reproduce it. Both studies
use the untruncated theory without matter. The GFMC lattice has $3L^3=192$ links and as many
plaquettes, against our $144$ and $108$, so differences from it include effects of the boundary
conditions as well as of the truncation. At large quark mass, the Hamiltonian we used in this paper (Eq.~\eqref{eq:HKS}) becomes a truncated pure gauge theory, as exact diagonalization of a single plaquette confirms. GFMC and Ref.~\cite{Spriggs:2025sea}
use $H=g^2[\sum_\ell\frac12E_\ell^2+\lambda\sum_\square(1-\frac12\mathrm{Tr}\,U_\square)]$ with
$\lambda=4/g^4$, whose magnetic term is twice ours. We compare at equal ratio of the coefficient of
$\mathrm{Tr}\,U_\square$ to that of $\frac12E_\ell^2$: it is $\lambda/2$ in their Hamiltonian and, since
$\mathrm{Tr}\,U^\dagger_\square=\mathrm{Tr}\,U_\square$ for SU(2), $(1/\gtwo)/\gtwo=1/g^4$ in ours,
Eq.~\eqref{eq:HKS}. Our $g$ therefore corresponds to $\lambda=2/g^4$, and their
$\langle\frac12\mathrm{Tr}\,U_\square\rangle$ is our $\Bdens/2$.
\begin{figure}[t]
\centering
\includegraphics[width=0.45\textwidth]{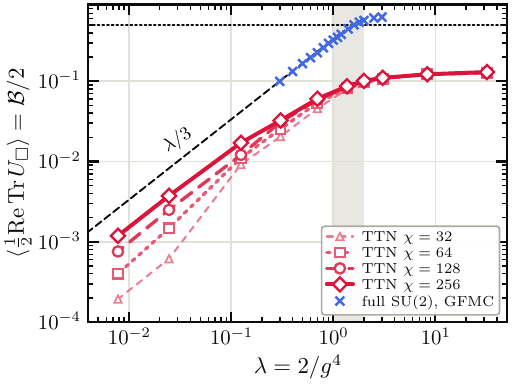}
\caption{Plaquette at strong coupling,
$\langle\frac12\mathrm{Re\,Tr}\,U_\square\rangle=\Bdens/2$ [Eq.~\eqref{eq:plaqexp}], against
$\lambda=2/g^4$~\cite{Chin:1985exact,Spriggs:2025sea}. Lines with open markers: TTN at each $\chi$.
Crosses: Green's-function Monte Carlo (GFMC)~\cite{Chin:1985exact} for full SU(2) pure gauge theory on a periodic $4^3$ lattice.
Dashed line: the leading strong-coupling order, $\Bdens/2=c_{\rm l}=2/(3g^4)=\lambda/3$, with
$c_{\rm l}$ from Eq.~\eqref{eq:cmcl}, independent of the quarks and of the lattice size. Dotted line:
$\frac12$, the largest plaquette in the hardcore-gluon truncation $j\le\half$, where a link carries at
most one quantum of flux. Gray band: crossover of the full theory,
$1\le\lambda\le2$~\cite{Spriggs:2025sea}.}
\label{fig:loops}
\end{figure}
In Figure~\ref{fig:loops}, we compare the expectation value of plaquettes. At large $g$, the plaquette approaches the leading order $\lambda/3$ in our model and in the full theory alike, with or without quarks and on any lattice, and the Green's-function Monte Carlo (GFMC) plaquette still lies on it at its smallest coupling, $\lambda=0.3$
($g\approx1.6$). The TTN stays below half of $\lambda/3$ at every $g\ge1.6$, so its deficit
(Sec.~\ref{sec:plaq}) is an error of the tree at these bond dimensions, not an effect of the
truncation, the boundaries, or the matter. At
smaller $g$ we cannot separate the truncation from the error of the TTN. There the plaquette of the full theory rises much faster than the exact truncated plaquette of $2^3$, which cannot exceed $\frac12$ in this normalization, and ours lies below both. Ref.~\cite{Spriggs:2025sea} places the crossover of the full theory at $1\le\lambda\le2$, i.e.\ $1\le g\le1.19$, and our plaquette rises fastest between $g=1.1$ and $1$, inside this window.

\section{Summary and discussion}\label{sec:discussion}

In this work, we push the limits of classical computation and present the first study of the ground state of truncated $(3{+}1)$D SU(2) lattice gauge theory with one flavor of staggered quarks~\cite{Susskind1977, Burden:1986by}, using gauge-invariant dressed sites and $U(1)$-symmetric tree tensor networks (TTN) on a $4^3$ lattice with coupling ranging from $g=0.5$ to $4$. Using exact diagonalization on $2^3$, we find that the nature of the entanglement of a planar cut changes across the crossover. On the strong-coupling side it comes from mesons that cross the cut; on the weak-coupling side from flux loops that pierce it. On $2^3$ the amplitudes of the two channels cross near $g\approx1.2$ and their entropies near $1.25$, where first-order perturbation theory puts the crossing. Near the same couplings the particle density of our $4^3$ states has a broad maximum, and just below them, between $g=1.1$ and $1$, their plaquette rises fastest. Our TTNs capture most of the meson part of the entanglement but little of the loop
part, and at strong coupling even the $\chi=256$ tree gives less than half of the leading-order
plaquette. The nonlocal magic is independent of the qubit encoding, and its reference-state upper bound and its anti-flatness lower bound follow from the Schmidt spectrum at negligible cost. 
On the exact $2^3$ lattice, both bounds peak in the crossover, similar to the results for
$(1{+}1)$D and $(2{+}1)$D~\cite{Jha:2026ror,Jha:2026magic2d}. 
On $4^3$ we cannot test this, since $\MNL$ of our states closely follows $S$ and neither is 
converged in $\chi$. 

Our work has several limitations. (i)~The truncation $j\le\half$ is the smallest non-Abelian truncation and has no continuum limit by itself, so our results describe the truncated lattice theory at some fixed lattice spacing. (ii)~Increasing $\chi$ recovers the missing
loops only slowly for small $g$. At $0.7\le g\le1.1$, $S$ still grows by $\sim 16-20\%$ from $\chi=128$
to $256$ (Table~\ref{tab:chi}). If the bond
dimension at which $S$ saturates scales as $\ln\chi_s=cL^2$ with $\chi_s\ge256$, then $c\gtrsim0.35$, and a $6^3$ lattice would need $\chi_s \approx2.62\times10^5$, a likely impossible task for even a supercomputer. 
With one lattice size and a Schmidt spectrum that is far from flat this is only an order-of-magnitude estimate, and since our $S$ misses most of the loop entanglement, it is a lower bound. At weak coupling, the entanglement is spread over many loop patterns of small weight, which are
the first to be dropped when the Schmidt spectrum is truncated, and the electric basis of our truncation is a poor basis for these loops.  
In addition, we do not find the peak of the nonlocal magic in the crossover that was observed 
in lower dimensions~\cite{Jha:2026magic2d, Jha:2026ror}. (iii)~At strong coupling, the plaquette is far from convergence. 
One possible extension of our work is to test whether a magnetic or mixed basis~\cite{DAndrea2024,Fontana2025} can improve the results obtained here for a given fixed bond dimension.

The $U(1)$-symmetric tree we used here is applicable (in principle) to any baryon sector, so finite-density studies of the $(3{+}1)$D SU(2) theory along the lines of Ref.~\cite{Cataldi2024} can likely be done. The same TTN, evolved in real time, would extend the string-breaking study of
$(3{+}1)$D QED~\cite{Zwolfer2026} to a non-Abelian theory. In order to improve on the results presented here, we are exploring other methods such as higher-dimensional tensor networks, for example PEPS~\cite{Verstraete:2004cf}, and Clifford-augmented matrix-product states (CAMPS)~\cite{Qian2024,Kemper:2026iaf}, which can likely reduce the bond dimension required for same convergence. Even with these improvements, lattices of $6^3$ sites with hardcore gluon truncation may remain out of reach. One alternative approach to prepare ground states and understand dynamics in three-dimensional non-Abelian lattice gauge theories is to use fault-tolerant quantum computers, which are not limited by entanglement or magic. It remains to be seen whether they can achieve this task in practice.

\paragraph{Data and code availability.} The TTN calculations used \texttt{qtealeaves}~\cite{QTea} with its symmetric GPU backend \texttt{qredtea}. The code that produced the figures and tables will be available on request after publication.

\acknowledgments
R.G.J., J.I.T., B.N.B., and A.F.K. are supported by the U.S. Department of Energy, Advanced Scientific Computing Research, under contract number DE-SC0025384. The authors made use of Anthropic's Claude Opus 5.5 and Fable 5.2 for drawing figures, debugging, optimization, and benchmarking against a snake-ordered matrix-product-state (MPS) code and for improving the presentation of the manuscript. We acknowledge the computing resources provided by North Carolina State University High Performance Computing Services Core Facility (RRID:SCR\_022168), especially the use of
\texttt{H200}, \texttt{H100}, and \texttt{A100} GPUs that enabled tensor network computations at $\chi\ge128$ with costs provided in Table~\ref{tab:cost}.

\appendix

\section{Staggered fermions}\label{app:staggered}
For each color, the naive lattice Dirac Hamiltonian 
$\mathbf{H}_\text{naive} =\sum_{\bm x} [-\frac i2\sum_\mu \Psi ^\dagger_{\bm x}\alpha_\mu U_{\bm x,\mu}
\Psi_{\bm x+\hat\mu}+\text{H.c.}+m \Psi^\dagger_{\bm x}\beta \Psi_{\bm x}]  $ 
has the spectrum
$\pm(m^2+\sum_\mu\sin^2k_\mu)^{1/2}$, which describes eight ($2^D$ for $D=3$) Dirac fermions, one at each corner of the
Brillouin zone. The site-dependent change of basis $\Psi_{\bm x}=T_{\bm x}\chi_{\bm x}$,
$T_{\bm x}=\alpha_1^{x}\alpha_2^{y}\alpha_3^{z}$, gives
\begin{equation}
  T^\dagger_{\bm x}\alpha_\mu T_{\bm x+\hat\mu}=\eta_\mu(\bm x)\,\openone,\qquad
  \eta_\mu(\bm x)=(-1)^{\sum_{\nu<\mu}x_\nu},\qquad T^\dagger_{\bm x}\beta T_{\bm x}=s(\bm x)\beta,
  \label{eq:etaderiv}
\end{equation}
so the four Dirac spinor components decouple. Keeping one of them,
$\psi_{\bm x}\equiv\chi^{(1)}_{\bm x}$, gives Eq.~\eqref{eq:HKS}: a color
doublet per site, whose eight one-component fields on an elementary cube carry two tastes of
four-component Dirac fermions~\cite{Susskind1977,Catterall2025}. The anticommutation of the $\alpha_\mu$
survives only in the phases $\eta_\mu$, whose product around every plaquette is $-1$. The overall sign of the hopping is a convention, since $\psi_{\bm x}\to s(\bm x)\psi_{\bm x}$ reverses it. The lattice
keeps only a discrete subgroup of the flavor symmetry, generated by one-site shifts with site-dependent
signs; the odd shifts act as discrete axial transformations and are broken by the
mass term~\cite{Catterall2024,Catterall2025}. 
The $2^3$ and $4^3$ lattices can each be tiled by complete $2\times2\times2$ cells for the spin--taste reconstruction. This, however, does not guarantee that corresponding excitations of the two tastes have the same energy on a finite open lattice. All lattices studied here have equal numbers of even and odd sites, so the bare staggered vacuum has $\Ntot=V$ and lies in the zero-baryon sector.

\section{Dressed sites and the Hamiltonian}\label{app:dressed}\label{app:derivation}

\subsection{Setup of the construction}

Before Gauss's law is imposed, a site with $k$ links ($k=3$ at a corner up to $k=6$ in the bulk) has
a space of dimension $4\cdot3^k$: the tensor product of the matter space ($\mathbf{1} \oplus \mathbf{2} \oplus \mathbf{1}$) and one rishon ($\mathbf{1} \oplus \mathbf{2}$) space per link. The matter space holds the two color modes $\psi_{\cR}$ and $\psi_{\cG}$, each empty or occupied, so it has the four states $\ket0$, $\ket{\cR}$, $\ket{\cG}$, $\ket{\cR\cG}$. Each rishon is
hardcore, either empty or holding one color, and has the three states $\ket0$, $\ket{\cR}$,
$\ket{\cG}$ (Appendix~\ref{app:rishon}). A bulk site therefore starts from $4\cdot3^6=2916$ states. However, we only keep the color singlets, that is, the kernel of the vertex Casimir $\hat{\bm G}^2$ of
Eq.~\eqref{eq:gauss}, which has dimension $\Dloc_k$. The leg Casimirs $\hat T^2_\ell=\tfrac34\hat
n_\ell$ and the matter number $\Nop$ commute with $\hat{\bm G}^2$ and with each other, so they can be
diagonalized together inside this kernel. 
Each basis vector is then projected
onto its exact matter-number sector and the set re-orthonormalized. We express every operator of Eq.~\eqref{eq:H} in this basis. A change of local basis is a product of on-site unitaries, so it leaves the energies, the Schmidt spectra, and $\MNL$ unchanged.

\subsection{Rishon operator and fermionic signs}\label{app:rishon}\label{app:signs}
Each leg of a site carries a rishon with basis $\ket0$, $\ket{\cR}$, $\ket{\cG}$. The rishon operator
$\hat\zeta_c$ must change the occupation in both directions, because $U$ takes the empty link to
the occupied one and back ($j=1$ is truncated and not allowed), and it must transform under color rotations like the
quark annihilator $\psi_c$, so that $\sum_c\psi^\dagger_c\hat\zeta_c$ and
$\sum_c\hat\zeta_c\hat\zeta^\dagger_c$ are color singlets. Conservation of the color charge $\hat T^z$
allows two moves for each color, and the raising operator $\hat T^+$ fixes their relative sign, which
gives
\begin{equation}
  \hat\zeta_{c}=\kappa\Big(\ket0\!\bra c+\sum_{c'}\epsilon_{cc'}\ket{c'}\!\bra0\Big),
  \qquad \epsilon_{\cR\cG}=-\epsilon_{\cG\cR}=1,\qquad \kappa=2^{-1/4}.
  \label{eq:zeta}
\end{equation}
The antisymmetric $\epsilon$ expresses the equivalence of the conjugate and fundamental representations
of SU(2), $\epsilon(\sigma^a)^T\epsilon^{-1}=-\sigma^a$, and makes $[\hat T^a,\hat\zeta_c]=-\sum_{c'}
(\sigma^a/2)_{cc'}\hat\zeta_{c'}$, as for the quarks. The size $\kappa$ follows from the link: in the
group-element basis $U^{cc'}$ takes the empty link to the occupied one with a matrix element of modulus $1/\sqrt2$,
and $U$ contains two rishon operators, so $\kappa^2=1/\sqrt2$~\cite{Cataldi2024}.
We call an operator \emph{odd} if it changes the fermion number of its mode by an odd number. All signs below
follow from one rule: odd operators on different modes anticommute. For the
rishons it is a choice that keeps the theory local: with anticommuting rishons the link operator and the
arrival operator $\psi^\dagger\hat\zeta$ are even, so every gauge-invariant term is a product of even
on-site operators and needs no string between sites.

\subsection{Link and site terms}\label{app:link}\label{app:terms}
The link operator
\begin{equation}
  U^{cc'}_{\bm x,\mu}=\hat\zeta_{\bm x,+\mu,c}\,\hat\zeta^\dagger_{\bm x+\hat\mu,-\mu,c'},\qquad
  \big(U^\dagger_{\bm x,\mu}\big)^{cc'}=\hat\zeta_{\bm x+\hat\mu,-\mu,c}\,\hat\zeta^\dagger_{\bm x,+\mu,c'},
  \label{eq:Ulink}
\end{equation}
flips both rishons of the link and never breaks the link constraint. Both forms follow one
\emph{step rule}: a step
from site $A$ to its neighbor $B$ contributes $\hat\zeta_{A,\ell_A,c}\hat\zeta^\dagger_{B,\ell_B,c'}$,
with $\ell_A$ the leg of $A$ that points to $B$; the site the step leaves carries $\hat\zeta$, the site it
enters $\hat\zeta^\dagger$. The mass term is $m\sum_{\bm x}s(\bm x)\Nop_{\bm x}$. On the physical
subspace $\mathbf{E^2} _{\bm x,\mu}=\half(\hat T^2_{\bm x,+\mu}+\hat T^2_{\bm x+\hat\mu,-\mu})$, and
collecting the half-links by site gives $\sum_{\bm x,\mu}\mathbf{E^2} _{\bm x,\mu}=\sum_{\bm x}\Gammaop_{\bm
x}$. Inserting Eq.~\eqref{eq:Ulink} into the hopping term gives a product of four operators,
$\psi^\dagger_{\bm x}\hat\zeta_{\bm x,+\mu}\hat\zeta^\dagger_{\bm x+\hat\mu,-\mu}\psi_{\bm x+\hat\mu}$,
in which the two operators of site $\bm x$ already stand next to each other, and so do the two of site
$\bm x+\hat\mu$. Grouping them by site therefore moves no operator past another, so the hopping term keeps its sign, unlike the plaquette (Appendix~\ref{app:plaq}):
\begin{equation}
  \sum_{c,c'}\psi^\dagger_{\bm x,c}U^{cc'}_{\bm x,\mu}\psi_{\bm x+\hat\mu,c'}
  =\Big(\sum_c\psi^\dagger_{\bm x,c}\hat\zeta_{\bm x,+\mu,c}\Big)
    \Big(\sum_{c'}\hat\zeta^\dagger_{\bm x+\hat\mu,-\mu,c'}\psi_{\bm x+\hat\mu,c'}\Big)
  =\hat Q^\dagger_{\bm x,+\mu}\hat Q_{\bm x+\hat\mu,-\mu}:
  \label{eq:hopderiv}
\end{equation}
a quark that hops across an empty link leaves a line of flux behind it. Since $\hat\zeta$ and
$\psi$ transform alike, every operator with a color index summed between a $\psi^\dagger$ and a
$\hat\zeta$, or a $\hat\zeta$ and a $\hat\zeta^\dagger$, commutes with the Gauss-law generators and maps
the singlet space of a site into itself.

\subsection{The plaquette and the factor of \texorpdfstring{$-1$}{-1}}\label{app:plaq}
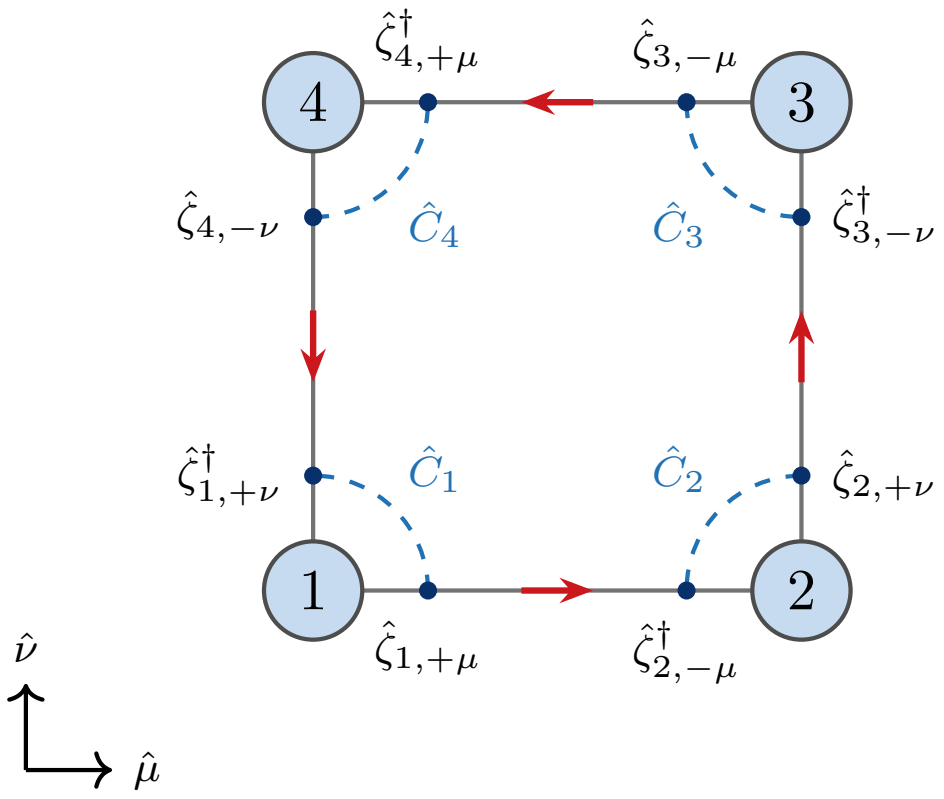
\begin{figure}[t]
\centering
\begin{tikzpicture}[scale=0.95,
    site/.style={circle,draw=black!70,thick,fill=fLight,minimum size=6.5mm,inner sep=0pt},
    ris/.style={circle,fill=fDark,inner sep=1.2pt},
    lab/.style={font=\scriptsize}]
  \def\a{3.4}\def\r{0.8}
  \draw[thick,black!55] (0,0) rectangle (\a,\a);
  \draw[fBlue,thick,dashed] (\r,0) arc[start angle=0,end angle=90,radius=\r];
  \draw[fBlue,thick,dashed] (\a,\r) arc[start angle=90,end angle=180,radius=\r];
  \draw[fBlue,thick,dashed] (\a-\r,\a) arc[start angle=180,end angle=270,radius=\r];
  \draw[fBlue,thick,dashed] (0,\a-\r) arc[start angle=270,end angle=360,radius=\r];
  \draw[-{Stealth[length=2.2mm]},very thick,fRed] (0.5*\a-0.25,0) -- (0.5*\a+0.25,0);
  \draw[-{Stealth[length=2.2mm]},very thick,fRed] (\a,0.5*\a-0.25) -- (\a,0.5*\a+0.25);
  \draw[-{Stealth[length=2.2mm]},very thick,fRed] (0.5*\a+0.25,\a) -- (0.5*\a-0.25,\a);
  \draw[-{Stealth[length=2.2mm]},very thick,fRed] (0,0.5*\a+0.25) -- (0,0.5*\a-0.25);
  \node[site] at (0,0) {$1$};
  \node[site] at (\a,0) {$2$};
  \node[site] at (\a,\a) {$3$};
  \node[site] at (0,\a) {$4$};
  \node[ris,label={[lab]below:$\hat\zeta_{1,+\mu}$}] at (\r,0) {};
  \node[ris,label={[lab]below:$\hat\zeta^\dagger_{2,-\mu}$}] at (\a-\r,0) {};
  \node[ris,label={[lab]right:$\hat\zeta_{2,+\nu}$}] at (\a,\r) {};
  \node[ris,label={[lab]right:$\hat\zeta^\dagger_{3,-\nu}$}] at (\a,\a-\r) {};
  \node[ris,label={[lab]above:$\hat\zeta_{3,-\mu}$}] at (\a-\r,\a) {};
  \node[ris,label={[lab]above:$\hat\zeta^\dagger_{4,+\mu}$}] at (\r,\a) {};
  \node[ris,label={[lab]left:$\hat\zeta_{4,-\nu}$}] at (0,\a-\r) {};
  \node[ris,label={[lab]left:$\hat\zeta^\dagger_{1,+\nu}$}] at (0,\r) {};
  \node[lab,fBlue] at (0.85,0.85) {$\hat C_1$};
  \node[lab,fBlue] at (\a-0.85,0.85) {$\hat C_2$};
  \node[lab,fBlue] at (\a-0.85,\a-0.85) {$\hat C_3$};
  \node[lab,fBlue] at (0.85,\a-0.85) {$\hat C_4$};
  \draw[->,thick] (-2.0,-1.25) -- ++(0.6,0) node[right,lab] {$\hat\mu$};
  \draw[->,thick] (-2.0,-1.25) -- ++(0,0.6) node[above,lab] {$\hat\nu$};
\end{tikzpicture}
\caption{The plaquette of Eq.~\eqref{eq:plaq} and its eight rishons. The arrows give the loop
$\bm x_1\to\bm x_2\to\bm x_3\to\bm x_4\to\bm x_1$ of the trace, Eq.~\eqref{eq:trace8}. The dashed arcs join the two rishons of each site into the corner operator
$\hat C_k$.}
\label{fig:plaqrishons}
\end{figure}

Let us label the corners of a plaquette in the order of the loop, $\bm x_1=\bm x$, $\bm x_2=\bm x+\hat\mu$,
$\bm x_3=\bm x+\hat\mu+\hat\nu$, and $\bm x_4=\bm x+\hat\nu$, and abbreviate $\hat\zeta_{\bm x_k,\ell,c}$
as $\hat\zeta_{k,\ell,c}$. Applying the step rule to the four steps $1\to2\to3\to4\to1$ writes the
trace as a product of eight rishon operators on different modes,
\begin{equation}
  \Tr U_{\square}=\sum_{c_1c_2c_3c_4}
   \hat\zeta_{1,+\mu,c_1}\hat\zeta^\dagger_{2,-\mu,c_2}\,
   \hat\zeta_{2,+\nu,c_2}\hat\zeta^\dagger_{3,-\nu,c_3}\,
   \hat\zeta_{3,-\mu,c_3}\hat\zeta^\dagger_{4,+\mu,c_4}\,
   \hat\zeta_{4,-\nu,c_4}\hat\zeta^\dagger_{1,+\nu,c_1} .
  \label{eq:trace8}
\end{equation}
Figure~\ref{fig:plaqrishons} shows the eight operators on the plaquette and how they group into the
corner operators of the four sites.
Moving the last operator to the second position, next to $\hat\zeta_{1,+\mu}$, passes six odd
operators, $(-1)^6=1$, and leaves four pairs, one
per site, each carrying only its site's color index. The pair of site $1$ has the order
$\hat\zeta\hat\zeta^\dagger$ of the corner operator. At sites $2$, $3$, and $4$ the loop arrives before
it leaves, and swapping each pair, whose operators act on different legs, gives one sign each:
\begin{equation}
  \Tr U_{\square}=(-1)^3\,
  \hat C^{(+\mu,+\nu)}_{\bm x_1}\,\hat C^{(+\nu,-\mu)}_{\bm x_2}\,
  \hat C^{(-\mu,-\nu)}_{\bm x_3}\,\hat C^{(-\nu,+\mu)}_{\bm x_4}=\plaq^{\,\mu\nu}_{\bm x}.
  \label{eq:plaqderiv}
\end{equation}
The sign\footnote{We thank Claude Opus 5.5 for finding this factor of $-1$ in the initial version of the code.} comes from writing the links in terms of fermionic rishons. 

\label{app:full}
\section{Perturbative estimate of the meson--loop crossover}\label{app:cmcl}
We derive Eq.~\eqref{eq:cmcl} and the couplings at which loops overtake mesons and meson pairs. Write
$\mathbf{H}=\mathbf{H}^{(0)}+\mathbf{H}^{(1)}$, with $\mathbf{H}^{(0)}$ the mass and electric terms of Eq.~\eqref{eq:HKS}, diagonal
in the occupations and the link representations $j$, and $\mathbf{H}^{(1)}$ the hopping and magnetic terms; the
penalty term vanishes on the gauge-invariant states used here. The ground state of $\mathbf{H}^{(0)}$ is the
bare staggered vacuum $\ket{\Omega}$ (even sites empty, odd sites doubly occupied, all links in $j=0$),
with $E_\Omega=-mV$. To first order,
\begin{equation}  \ket{\psi}=\ket{\Omega}+\sum_{n\neq\Omega}c_n\ket{n},\qquad
c_n=\frac{\bra{n}\mathbf{H}^{(1)}\ket{\Omega}}{E_\Omega-E_n},
  \label{eq:pt1}
\end{equation}
and $c_n$ is the amplitude of $\ket{n}$ relative to the vacuum.

\textit{Meson.} On a link with $\bm x$ even, only the part $-it\eta_\mu(\bm x)\sum_{cc'}\psi^\dagger_{\bm x,c}U^{cc'}_{\bm x,\mu}\psi_{\bm x+\hat\mu,c'}$
of the hopping acts on $\ket{\Omega}$. By Eqs.~\eqref{eq:zeta} and~\eqref{eq:Ulink}, $U^{cc'}$
takes the empty link to one of its four occupied states with modulus $\kappa^2=1/\sqrt2$, different
$(c,c')$ giving different states, so the four terms are orthogonal and the meson state has norm
$\sqrt2$. The matrix element has modulus $\sqrt2\,t$, and the meson costs $2m$ in mass and $3\gtwo/8$ in
electric energy [Eq.~\eqref{eq:E2}]. Hence $|c_{\rm m}|=\sqrt2\,t/(2m+3\gtwo/8)$, the first expression
of Eq.~\eqref{eq:cmcl} for $t=\half$.

\textit{Loop.} For SU(2) $\Tr U^\dagger_\square=\Tr U_\square$, so the magnetic term on a
plaquette is $-\Tr U_\square/\gtwo$. $\Tr U_\square\ket{\Omega}$ has $16$ orthogonal terms of
modulus $(1/\sqrt2)^4$ and is normalized, and it puts $j=\half$ on four links, which costs
$3\gtwo/2$. Hence $c_{\rm l}=(1/\gtwo)/(3\gtwo/2)=2/(3g^4)$, the second expression of
Eq.~\eqref{eq:cmcl}, in phase with the vacuum. It gives $\Bdens\simeq2c_{\rm l}=4/(3g^4)$
(Sec.~\ref{sec:mag}).

\textit{Schmidt values.} In the dressed-site basis both states are products of site singlets, so a meson on a cut link or a loop on a plaquette that straddles the cut is a product of a state of $A$ and a state of $B$ with its own $N_A$ and flux pattern on the cut. To leading order the largest Schmidt value of its block, relative to the vacuum block, is $|c_{\rm m}|$ or $c_{\rm l}$, the quantities compared with ED in Sec.~\ref{sec:mesonloop}.

\textit{Pairs and crossings.} Two mesons on neighboring cut links move fermions in opposite directions,
leave $N_A$ unchanged, and put flux on the same two cut links as a loop. At second order the two orders
of the hops give together $2t^2/(2m+3\gtwo/8)^2=c_{\rm m}^2$, so loops outweigh pairs when
$c_{\rm l}>c_{\rm m}^2$, i.e.\ for $\gtwo<4m/(\sqrt3-\frac34)$, or $g<2.02$ at $m=1$. Setting
$c_{\rm l}=c_{\rm m}$ gives $3g^4=2\sqrt2\,(2m+3\gtwo/8)$, whose positive root at $m=1$ is $g=1.25$,
where both amplitudes are $0.27$. The estimate needs $|c_n|\ll1$: $|c_{\rm m}|\le\sqrt2\,t/(2m)=0.35$
at every $g$, but $c_{\rm l}\ll1$ only for $g\gg(2/3)^{1/4}\approx0.9$, so the crossing is located only
approximately. The exact $2^3$ amplitudes cross at $g\approx1.2$ (Sec.~\ref{sec:mesonloop}).

\begin{table}[t]
\caption{Root-bond charge sectors of the $\chi=128, 256$ ground states on $4^3$ lattice. As in Sec.~\ref{sec:ent}, $p_Q$ is the weight of the sector with $N_A=Q$ fermions in half $A$: $Q=V/2=32$ is
the neutral sector, and $Q=31$ and $33$ are the sectors in which one fermion has crossed the cut. The
columns give the total weight $p_{\rm ch}=1-p_{32}$ of the charged sectors; the parts of $S$ of
Eq.~\eqref{eq:Ssplit} in bits, whose sum $S_{\rm num}+S_{\rm ch}+S_0$ equals $S$ of
Table~\ref{tab:data}; the number $n_0$ of the $\chi$ Schmidt states that lie in the neutral sector;
and $\mathrm{asym}=(p_{31}-p_{33})/(p_{31}+p_{33})$. The exact ground state has $p_Q=p_{V-Q}$ and hence $\mathrm{asym}=0$, so a nonzero value measures how far the tree breaks this symmetry.}
\label{tab:sectors}
\centering
\footnotesize
\setlength{\tabcolsep}{6pt}
\IfFileExists{tab_sectors.tex}{\begin{tabular}{cccccccc}
\toprule
$g$ & $\chi$ & $p_{\rm ch}$ & $S_{\rm num}$ & $S_{\rm ch}$ & $S_0$ & $n_0$ & asym\\
\midrule
$4$ & 128 & $0.089$ & $0.534$ & $0.269$ & $0.013$ & 25 & $+0.002$\\
$4$ & 256 & $0.095$ & $0.566$ & $0.290$ & $0.019$ & 33 & $-0.010$\\
\addlinespace[2pt]
$3$ & 128 & $0.144$ & $0.762$ & $0.435$ & $0.034$ & 25 & $+0.001$\\
$3$ & 256 & $0.160$ & $0.828$ & $0.488$ & $0.055$ & 39 & $-0.007$\\
\addlinespace[2pt]
$2$ & 128 & $0.208$ & $0.992$ & $0.629$ & $0.072$ & 25 & $+0.011$\\
$2$ & 256 & $0.240$ & $1.113$ & $0.744$ & $0.114$ & 35 & $+0.001$\\
\addlinespace[2pt]
$1.6$ & 128 & $0.246$ & $1.124$ & $0.749$ & $0.128$ & 37 & $-0.005$\\
$1.6$ & 256 & $0.271$ & $1.208$ & $0.837$ & $0.182$ & 45 & $-0.003$\\
\addlinespace[2pt]
$1.3$ & 128 & $0.258$ & $1.160$ & $0.779$ & $0.142$ & 37 & $-0.010$\\
$1.3$ & 256 & $0.282$ & $1.246$ & $0.866$ & $0.172$ & 38 & $-0.002$\\
\addlinespace[2pt]
$1.1$ & 128 & $0.253$ & $1.148$ & $0.757$ & $0.129$ & 35 & $+0.016$\\
$1.1$ & 256 & $0.289$ & $1.267$ & $0.884$ & $0.203$ & 44 & $+0.026$\\
\addlinespace[2pt]
$1$ & 128 & $0.254$ & $1.152$ & $0.744$ & $0.122$ & 33 & $+0.021$\\
$1$ & 256 & $0.297$ & $1.295$ & $0.901$ & $0.196$ & 39 & $+0.002$\\
\addlinespace[2pt]
$0.9$ & 128 & $0.258$ & $1.163$ & $0.746$ & $0.125$ & 33 & $+0.028$\\
$0.9$ & 256 & $0.304$ & $1.317$ & $0.917$ & $0.207$ & 40 & $+0.006$\\
\addlinespace[2pt]
$0.7$ & 128 & $0.274$ & $1.217$ & $0.778$ & $0.140$ & 34 & $+0.039$\\
$0.7$ & 256 & $0.322$ & $1.370$ & $0.956$ & $0.233$ & 40 & $+0.017$\\
\addlinespace[2pt]
$0.5$ & 128 & $0.297$ & $1.287$ & $0.820$ & $0.164$ & 34 & $+0.077$\\
$0.5$ & 256 & $0.307$ & $1.324$ & $0.854$ & $0.211$ & 40 & $-0.017$\\
\bottomrule
\end{tabular}
}{\placeholder{3cm}{Table~\ref{tab:sectors} placeholder (\texttt{tab\_sectors.tex}).}}
\end{table}

\begin{table}[t]
\caption{Computational cost for preparing the ground states using TTN of Table~\ref{tab:data}, with the average per state in parentheses: CPU core-hours ($32$ cores) and GPU-hours (one GPU, $\chi\ge128$). At $\chi=256$ an H200 is about $2$--$3$ times faster than an H100, which in turn is about $1.5$--$2$ times faster than an A100.}
\label{tab:cost}
\centering
\IfFileExists{tab_cost.tex}{\footnotesize
\begin{tabular}{cc@{\hspace{12pt}}c@{\hspace{12pt}}cl}
\hline\hline
$\chi$ & states & CPU core-hours & GPU-hours & GPUs \\
\hline
$32$ & $10$ & $345$ (34) & -- & -- \\
$64$ & $10$ & $1109$ (111) & -- & -- \\
$128$ & $10$ & -- & $22$ (2.2) & H200 \\
$256$ & $10$ & -- & $193$ (19) & H200 33.8, H100 10.6, A100 148.4 \\
post-processing & $40$ & $24$ (0.6) & -- & -- \\
\hline
total & $40$ & $1478$ & $215$ & \\
\hline\hline
\end{tabular}
}{\placeholder{2.5cm}{Table~\ref{tab:cost} placeholder (\texttt{tab\_cost.tex}).}}
\end{table}

\begin{landscape}
\begin{table}
\caption{The data of Figs.~\ref{fig:conv} and \ref{fig:scan} and the terms of Eq.~\eqref{eq:decomp}, measured on the saved state of each run ($4^3$, $m=1$, $\lambda_{\rm p}=8$). $\epsilon=E/V$; the terms are summed over the lattice; $|E_{\rm pen}|\le1.4\times10^{-6}|E|$, and its negative entries are round-off; $\langle\Ntot\rangle=64$ in every run. $\Bdens$ is the mean over all plaquettes and
$\Bdens_{xy}$, $\Bdens_{yz}$, $\Bdens_{zx}$ the means over each plane. In the exact ground state of a cube, the three are equal, and their difference is an error of the truncated tree, whose \emph{Hilbert curve} order treats the axes differently.}
\label{tab:data}
\centering
\scriptsize
\setlength{\tabcolsep}{9.1pt}
\renewcommand{\arraystretch}{1.06}
\IfFileExists{tab_data.tex}{\begin{adjustbox}{max width=\linewidth,max totalheight=0.845\textheight}\begin{tabular}{|c|c|c|c|c|c|c|c|c|c|c|c|c|c|c|c|c|c|}
\hline
 &  &  &  &  &  &  &  & $-\log_2$ &  & \multicolumn{5}{c|}{terms of Eq.~\eqref{eq:decomp}} & \multicolumn{3}{c|}{by plane}\\
\cline{11-18}
$g$ & $\chi$ & $\epsilon$ & $\Edens$ & $\Bdens$ & $\rho$ & $S$ & $\widetilde{\mathcal{M}}_2^{\rm NL}$ & $(1-4F)$ & $4F_{U(1)}$ & $E_m$ & $E_E$ & $E_{\rm hop}$ & $E_B$ & $E_{\rm pen}$ & $\Bdens_{xy}$ & $\Bdens_{yz}$ & $\Bdens_{zx}$\\
\hline
$4$ & 32 & $-1.13052$ & $0.0063$ & $0.00039$ & $0.0296$ & $0.606$ & $0.378$ & $0.339$ & $0.0005$ & $-62.11$ & $5.481$ & $-15.72$ & $-0.00261$ & $-2{\times}10^{-8}$ & $0.00029$ & $0.00030$ & $0.00057$\\
\hline
$4$ & 64 & $-1.13430$ & $0.0068$ & $0.00080$ & $0.0316$ & $0.752$ & $0.484$ & $0.418$ & $0.0023$ & $-61.98$ & $5.858$ & $-16.47$ & $-0.00540$ & $7{\times}10^{-7}$ & $0.00058$ & $0.00071$ & $0.00111$\\
\hline
$4$ & 128 & $-1.13530$ & $0.0069$ & $0.00152$ & $0.0323$ & $0.817$ & $0.530$ & $0.450$ & $0.0030$ & $-61.93$ & $5.964$ & $-16.68$ & $-0.0102$ & $2{\times}10^{-6}$ & $0.00163$ & $0.00136$ & $0.00156$\\
\hline
$4$ & 256 & $-1.13628$ & $0.0070$ & $0.00237$ & $0.0330$ & $0.875$ & $0.568$ & $0.475$ & $0.0043$ & $-61.89$ & $6.071$ & $-16.89$ & $-0.0160$ & $8{\times}10^{-6}$ & $0.00265$ & $0.00215$ & $0.00232$\\
\hhline{*{18}{|=}|}
$3$ & 32 & $-1.18244$ & $0.0121$ & $0.00123$ & $0.0560$ & $0.831$ & $0.555$ & $0.467$ & $0.0019$ & $-60.41$ & $5.871$ & $-21.12$ & $-0.0148$ & $3{\times}10^{-6}$ & $0.00093$ & $0.00104$ & $0.00172$\\
\hline
$3$ & 64 & $-1.19033$ & $0.0131$ & $0.00295$ & $0.0609$ & $1.107$ & $0.768$ & $0.592$ & $0.0064$ & $-60.10$ & $6.384$ & $-22.43$ & $-0.0354$ & $4{\times}10^{-6}$ & $0.00192$ & $0.00350$ & $0.00343$\\
\hline
$3$ & 128 & $-1.19254$ & $0.0135$ & $0.00499$ & $0.0625$ & $1.232$ & $0.866$ & $0.637$ & $0.0079$ & $-60.00$ & $6.545$ & $-22.81$ & $-0.0599$ & $1{\times}10^{-6}$ & $0.00479$ & $0.00478$ & $0.00541$\\
\hline
$3$ & 256 & $-1.19513$ & $0.0139$ & $0.00747$ & $0.0645$ & $1.370$ & $0.968$ & $0.677$ & $0.0127$ & $-59.87$ & $6.752$ & $-23.28$ & $-0.0897$ & $1{\times}10^{-6}$ & $0.00866$ & $0.00670$ & $0.00706$\\
\hhline{*{18}{|=}|}
$2$ & 32 & $-1.25508$ & $0.0229$ & $0.01839$ & $0.1013$ & $1.050$ & $0.740$ & $0.578$ & $0.0046$ & $-57.52$ & $4.953$ & $-27.26$ & $-0.496$ & $5{\times}10^{-6}$ & $0.01929$ & $0.01735$ & $0.01852$\\
\hline
$2$ & 64 & $-1.26968$ & $0.0252$ & $0.02209$ & $0.1109$ & $1.493$ & $1.094$ & $0.714$ & $0.0140$ & $-56.90$ & $5.445$ & $-29.21$ & $-0.596$ & $4{\times}10^{-6}$ & $0.02257$ & $0.02053$ & $0.02318$\\
\hline
$2$ & 128 & $-1.27399$ & $0.0261$ & $0.02416$ & $0.1147$ & $1.693$ & $1.253$ & $0.744$ & $0.0169$ & $-56.66$ & $5.641$ & $-29.87$ & $-0.652$ & $3{\times}10^{-7}$ & $0.02505$ & $0.02267$ & $0.02477$\\
\hline
$2$ & 256 & $-1.28128$ & $0.0277$ & $0.03415$ & $0.1196$ & $1.970$ & $1.450$ & $0.754$ & $0.0260$ & $-56.35$ & $5.977$ & $-30.71$ & $-0.922$ & $1{\times}10^{-6}$ & $0.03885$ & $0.03065$ & $0.03295$\\
\hhline{*{18}{|=}|}
$1.6$ & 32 & $-1.29417$ & $0.0307$ & $0.04089$ & $0.1211$ & $1.065$ & $0.756$ & $0.586$ & $0.0056$ & $-56.25$ & $4.242$ & $-29.09$ & $-1.73$ & $2{\times}10^{-7}$ & $0.04779$ & $0.03321$ & $0.04168$\\
\hline
$1.6$ & 64 & $-1.31457$ & $0.0349$ & $0.05093$ & $0.1330$ & $1.591$ & $1.179$ & $0.730$ & $0.0179$ & $-55.49$ & $4.822$ & $-31.32$ & $-2.15$ & $1{\times}10^{-7}$ & $0.05903$ & $0.04094$ & $0.05283$\\
\hline
$1.6$ & 128 & $-1.32587$ & $0.0382$ & $0.06189$ & $0.1402$ & $2.001$ & $1.484$ & $0.751$ & $0.0292$ & $-55.03$ & $5.286$ & $-32.50$ & $-2.61$ & $3{\times}10^{-9}$ & $0.07419$ & $0.05056$ & $0.06092$\\
\hline
$1.6$ & 256 & $-1.32981$ & $0.0396$ & $0.06478$ & $0.1447$ & $2.227$ & $1.638$ & $0.736$ & $0.0406$ & $-54.74$ & $5.480$ & $-33.11$ & $-2.73$ & $1{\times}10^{-7}$ & $0.07989$ & $0.05204$ & $0.06241$\\
\hhline{*{18}{|=}|}
$1.3$ & 32 & $-1.34568$ & $0.0484$ & $0.09142$ & $0.1284$ & $0.950$ & $0.661$ & $0.534$ & $0.0037$ & $-55.78$ & $4.419$ & $-28.92$ & $-5.84$ & $2{\times}10^{-5}$ & $0.09989$ & $0.07603$ & $0.09833$\\
\hline
$1.3$ & 64 & $-1.37375$ & $0.0564$ & $0.10710$ & $0.1413$ & $1.545$ & $1.150$ & $0.722$ & $0.0192$ & $-54.96$ & $5.151$ & $-31.27$ & $-6.84$ & $2{\times}10^{-7}$ & $0.12258$ & $0.08881$ & $0.10990$\\
\hline
$1.3$ & 128 & $-1.39194$ & $0.0623$ & $0.11748$ & $0.1517$ & $2.080$ & $1.544$ & $0.744$ & $0.0323$ & $-54.29$ & $5.682$ & $-32.97$ & $-7.51$ & $3{\times}10^{-7}$ & $0.13750$ & $0.09778$ & $0.11716$\\
\hline
$1.3$ & 256 & $-1.39678$ & $0.0647$ & $0.12057$ & $0.1574$ & $2.284$ & $1.681$ & $0.724$ & $0.0387$ & $-53.93$ & $5.905$ & $-33.67$ & $-7.71$ & $2{\times}10^{-7}$ & $0.14139$ & $0.10061$ & $0.11971$\\
\hhline{*{18}{|=}|}
$1.1$ & 32 & $-1.41763$ & $0.0844$ & $0.15828$ & $0.1114$ & $0.779$ & $0.527$ & $0.449$ & $0.0027$ & $-56.87$ & $5.515$ & $-25.24$ & $-14.1$ & $3{\times}10^{-7}$ & $0.16291$ & $0.15079$ & $0.16116$\\
\hline
$1.1$ & 64 & $-1.45684$ & $0.0920$ & $0.16318$ & $0.1321$ & $1.448$ & $1.073$ & $0.705$ & $0.0158$ & $-55.55$ & $6.008$ & $-29.14$ & $-14.6$ & $-1{\times}10^{-7}$ & $0.17118$ & $0.15579$ & $0.16256$\\
\hline
$1.1$ & 128 & $-1.48163$ & $0.0989$ & $0.16847$ & $0.1474$ & $2.035$ & $1.512$ & $0.745$ & $0.0299$ & $-54.57$ & $6.464$ & $-31.69$ & $-15.0$ & $1{\times}10^{-4}$ & $0.17901$ & $0.15980$ & $0.16660$\\
\hline
$1.1$ & 256 & $-1.49255$ & $0.1031$ & $0.17254$ & $0.1567$ & $2.354$ & $1.724$ & $0.713$ & $0.0452$ & $-53.97$ & $6.738$ & $-32.89$ & $-15.4$ & $2{\times}10^{-5}$ & $0.18289$ & $0.16220$ & $0.17252$\\
\hhline{*{18}{|=}|}
$1$ & 32 & $-1.48974$ & $0.1111$ & $0.19060$ & $0.1014$ & $0.755$ & $0.510$ & $0.438$ & $0.0033$ & $-57.51$ & $6.001$ & $-23.25$ & $-20.6$ & $2{\times}10^{-5}$ & $0.19447$ & $0.18201$ & $0.19531$\\
\hline
$1$ & 64 & $-1.53269$ & $0.1169$ & $0.19255$ & $0.1225$ & $1.481$ & $1.099$ & $0.712$ & $0.0157$ & $-56.16$ & $6.315$ & $-27.45$ & $-20.8$ & $2{\times}10^{-6}$ & $0.19975$ & $0.18276$ & $0.19514$\\
\hline
$1$ & 128 & $-1.56090$ & $0.1276$ & $0.19938$ & $0.1394$ & $2.018$ & $1.503$ & $0.743$ & $0.0287$ & $-55.08$ & $6.890$ & $-30.17$ & $-21.5$ & $5{\times}10^{-6}$ & $0.20697$ & $0.18893$ & $0.20226$\\
\hline
$1$ & 256 & $-1.57237$ & $0.1319$ & $0.20148$ & $0.1501$ & $2.392$ & $1.750$ & $0.702$ & $0.0440$ & $-54.39$ & $7.121$ & $-31.60$ & $-21.8$ & $3{\times}10^{-6}$ & $0.20989$ & $0.19136$ & $0.20318$\\
\hhline{*{18}{|=}|}
$0.9$ & 32 & $-1.58943$ & $0.1392$ & $0.21170$ & $0.0928$ & $0.699$ & $0.483$ & $0.420$ & $0.0038$ & $-58.06$ & $6.086$ & $-21.52$ & $-28.2$ & $-6{\times}10^{-9}$ & $0.21601$ & $0.20284$ & $0.21624$\\
\hline
$0.9$ & 64 & $-1.63502$ & $0.1468$ & $0.21520$ & $0.1112$ & $1.453$ & $1.078$ & $0.706$ & $0.0154$ & $-56.88$ & $6.422$ & $-25.49$ & $-28.7$ & $5{\times}10^{-9}$ & $0.22334$ & $0.20378$ & $0.21848$\\
\hline
$0.9$ & 128 & $-1.66668$ & $0.1564$ & $0.21849$ & $0.1310$ & $2.035$ & $1.518$ & $0.740$ & $0.0295$ & $-55.61$ & $6.839$ & $-28.76$ & $-29.1$ & $6{\times}10^{-6}$ & $0.22604$ & $0.20705$ & $0.22240$\\
\hline
$0.9$ & 256 & $-1.67952$ & $0.1607$ & $0.22005$ & $0.1425$ & $2.442$ & $1.782$ & $0.689$ & $0.0462$ & $-54.88$ & $7.031$ & $-30.30$ & $-29.3$ & $4{\times}10^{-6}$ & $0.22811$ & $0.20928$ & $0.22277$\\
\hhline{*{18}{|=}|}
$0.7$ & 32 & $-1.94458$ & $0.1928$ & $0.23965$ & $0.0663$ & $0.661$ & $0.459$ & $0.403$ & $0.0034$ & $-59.76$ & $5.100$ & $-16.97$ & $-52.8$ & $-3{\times}10^{-7}$ & $0.24734$ & $0.22654$ & $0.24508$\\
\hline
$0.7$ & 64 & $-2.00333$ & $0.2070$ & $0.24408$ & $0.0865$ & $1.558$ & $1.174$ & $0.724$ & $0.0187$ & $-58.46$ & $5.476$ & $-21.43$ & $-53.8$ & $9{\times}10^{-6}$ & $0.25329$ & $0.23142$ & $0.24754$\\
\hline
$0.7$ & 128 & $-2.03524$ & $0.2104$ & $0.24330$ & $0.1061$ & $2.134$ & $1.595$ & $0.724$ & $0.0331$ & $-57.21$ & $5.568$ & $-24.99$ & $-53.6$ & $4{\times}10^{-6}$ & $0.25110$ & $0.23183$ & $0.24697$\\
\hline
$0.7$ & 256 & $-2.05024$ & $0.2137$ & $0.24359$ & $0.1188$ & $2.559$ & $1.857$ & $0.657$ & $0.0516$ & $-56.40$ & $5.654$ & $-26.78$ & $-53.7$ & $2{\times}10^{-6}$ & $0.25168$ & $0.23267$ & $0.24642$\\
\hhline{*{18}{|=}|}
$0.5$ & 32 & $-2.81400$ & $0.2331$ & $0.25486$ & $0.0372$ & $0.705$ & $0.505$ & $0.436$ & $0.0047$ & $-61.62$ & $3.147$ & $-11.52$ & $-110$ & $1{\times}10^{-6}$ & $0.26515$ & $0.24056$ & $0.25886$\\
\hline
$0.5$ & 64 & $-2.88045$ & $0.2403$ & $0.25492$ & $0.0617$ & $1.834$ & $1.410$ & $0.734$ & $0.0270$ & $-60.05$ & $3.245$ & $-17.41$ & $-110$ & $3{\times}10^{-5}$ & $0.26443$ & $0.24168$ & $0.25866$\\
\hline
$0.5$ & 128 & $-2.90998$ & $0.2417$ & $0.25420$ & $0.0758$ & $2.271$ & $1.694$ & $0.693$ & $0.0388$ & $-59.15$ & $3.263$ & $-20.54$ & $-110$ & $7{\times}10^{-6}$ & $0.26286$ & $0.24188$ & $0.25788$\\
\hline
$0.5$ & 256 & $-2.95689$ & $0.2456$ & $0.25976$ & $0.0821$ & $2.390$ & $1.758$ & $0.673$ & $0.0498$ & $-58.75$ & $3.315$ & $-21.59$ & $-112$ & $8{\times}10^{-5}$ & $0.28071$ & $0.23634$ & $0.26225$\\
\hline
\end{tabular}
\end{adjustbox}}{\placeholder{4cm}{Table~\ref{tab:data} placeholder (\texttt{tab\_data.tex}).}}

\end{table}
\end{landscape}

\clearpage
\bibliographystyle{JHEP}
\bibliography{refs}
\end{document}